\documentclass{IEEEtran}
\usepackage{amsmath,amsfonts, amssymb}
\usepackage{algorithmic}
\usepackage{algorithm}
\usepackage{bm}
\usepackage{array}
\usepackage[caption=false,font=footnotesize]{subfig}
\usepackage{textcomp}
\usepackage{stfloats}
\usepackage{url}
\usepackage{verbatim}
\usepackage{graphicx}
\usepackage[nocompress]{cite}
\usepackage{multirow}
\usepackage[nolist]{acronym}
\usepackage[colorlinks=true, linkcolor=blue, citecolor=blue, urlcolor=blue]{hyperref}
\usepackage[capitalize]{cleveref}
\usepackage{ragged2e}
\usepackage{color}

\renewcommand{\arraystretch}{1.4}

\newcommand{\Estimate}[2]{\widetilde{\mathbf{#1}}^{\left( {\rm #2} \right)} }

\newcommand{\Hatt}[2]{\widehat{\mathbf{#1}}^{\left( {\rm #2} \right)} }
\newcommand{\BarX}[2]{\overline{\mathbf{#1}}^{\left( {\rm #2} \right)} }

\newcommand{\NoLine}[2]{\mathbf{#1}^{\left( {\rm #2} \right)} }

\newcommand{\TRx}[3]{#1_{\rm #2}^{\left( {\rm #3} \right)} }

\newcommand{\abs}[1]{ \left| #1 \right| }

\newcommand{\NormalBrackets}[1]{ \left( #1 \right) }
\newcommand{\SquareBrackets}[1]{ \left[ #1 \right] }
\newcommand{\CurlyBrackets}[1]{ \left\{ #1 \right\} }
\newcommand{\MultiBand}[3]{#1_{#2}^{\left( {\rm #3} \right)} }

\begin{document}
\begin{acronym}

\acro{5G}[5G]{fifth generation}
\acro{6G}[6G]{sixth generation}
\acro{3GPP}[3GPP]{3rd Generation Partnership Project}

\acro{AB}[AB]{alpha-beta}
\acro{ABG}[ABG]{alpha-beta-gamma}
\acro{ADC}[ADC]{analog-to-digital converter}
\acro{AoD}[AoD]{angle-of-departure}
\acro{AoA}[AoA]{angle-of-arrival}
\acro{AWG}[AWG]{Arbitrary Waveform Generator}
\acro{AWGN}[AWGN]{additive white Gaussian noise}

\acro{BER}[BER]{bit error ratio}

\acro{CDF}[CDF]{cumulative distribution function}
\acro{CI}[CI]{close-in}
\acro{CIR}{channel impulse response}
\acro{CW}[CW]{continuous wave}
\acro{CSIT}{channel state information at the transmitter}
\acro{CSI}{channel state information}
\acro{CTF}{channel transfer function}
\acro{CTF}[CTF]{channel transfer function}

\acro{D2D}[D2D]{device-to-device}
\acro{DAC}[DAC]{digital-to-analog converter}
\acro{DFT}[DFT]{discrete Fourier transform}
\acro{DPSS}[DPSS]{discrete prolate spheroidal sequences}
\acro{DR}[DR]{dynamic range}
\acro{DSD}{Doppler power spectral density}

\acro{EVD}[EVD]{eigenvalue decomposition}
\acro{eMBB}[eMBB]{enhanced mobile broadband}
\acro{EM}[EM]{expectation–maximization}

\acro{FDD}{frequency-division duplex}
\acro{FPGA}[FPGA]{Field Programmable Gate Array}
\acro{FR1}[FR1]{frequency range 1}
\acro{FR2}[FR2]{frequency range 2}
\acro{FR3}[FR3]{frequency range 3}
\acro{FSPL}[FSPL]{free space path loss}

\acro{GRU}{Gated Recurrent Unit}

\acro{HPBW}[HPBW]{half-power beamwidth}
\acro{HRPE}[HRPE]{high-resolution parameter estimation}
\acro{HST}[HST]{High-Speed Train}

\acro{IC}[IC]{Integrated Circuit}
\acro{ICI}[ICI]{Inter-Carrier Interference}
\acro{IDFT}[IDFT]{inverse discrete Fourier transform}
\acro{IF}[IF]{intermediate frequency}
\acro{IFFT}{Inverse Fast Fourier Transform}
\acro{ISI}[ISI]{Inter-Symbol Interference}
\acro{ITS}[ITS]{intelligent transportation systems}
\acro{ISI}[ISI]{Inter-Symbol Interference}

\acro{LMMSE}[LMMSE]{linear minimum mean square error}
\acro{LNA}[LNA]{low-noise amplifier}
\acro{LO}[LO]{local oscillator}
\acro{LOS}[LOS]{line-of-sight}
\acro{LSF}[LSF]{local scattering function}
\acro{LSTM}{long short-term memory}
\acro{LS}[LS]{least-squares}

\acro{MAC}[MAC]{medium access control}
\acro{MIMO}[MIMO]{multiple-input multiple-output}
\acro{ML}{machine learning}
\acro{MMW}[mmWave]{millimeter wave}
\acro{MoM}[MoM]{method-of-moments}
\acro{MPC}[MPC]{multipath component}
\acro{MRC}[MRC]{maximal ratio combining}
\acro{MSE}[MSE]{mean squared error}
\acro{MUSIC}[MUSIC]{multiple signal classification}

\acro{NR}[NR]{new radio}
\acro{NLOS}[NLOS]{non-line-of-sight}

\acro{OFDM}[OFDM]{orthogonal frequency-division multiplexing}
\acro{OOBA-BD}[OOBA-BD]{out-of-band aided beam-domain}
\acro{OBABE}[OBABE]{out-of-band aided beam-domain estimation}
\acro{OLOS}[OLOS]{obstructed line-of-sight}

\acro{PA}[PA]{power amplifier}
\acro{PAS}{power angular spectrum}
\acro{PDP}{power delay profile}
\acro{PCB}[PCB]{Printed Circuit Board}
\acro{PLE}[PLE]{path-loss exponent}

\acro{RF}[RF]{radio frequency}
\acro{RMS}[RMS]{root-mean-square}
\acro{RMSE}[RMSE]{root mean squared error}
\acro{RNN}{recurrent neural networks}
\acro{Rx}[Rx]{receiver}

\acro{QAM}[QAM]{quadrature amplitude modulation}

\acro{SAGE}[SAGE]{space-alternating generalized expectation maximization}
\acro{SE}[SE]{spectral efficiency}
\acro{SISO}[SISO]{single-input single-output}
\acro{SIMO}[SIMO]{single-input multiple-output}
\acro{SINR}[SINR]{signal-to-interference-and-noise ratio}
\acro{SMD}[SMD]{Surface Mount Device}
\acro{SNR}[SNR]{signal-to-noise ratio}
\acro{SVD}[SVD]{singular value decomposition}
\acro{SVM}[SVM]{support vector machine}

\acro{TDD}{time-division duplex}
\acro{TDL-A}[TDL-A]{tapped delay line A}
\acro{TDL-D}[TDL-D]{tapped delay line D}
\acro{Tx}[Tx]{transmitter}

\acro{URLLC}[URLLC]{ultra-reliable low-latency communication}
\acro{ULA}[ULA]{uniform linear array}
\acro{UPA}[UPA]{uniform planar array}

\acro{V2I}[V2I]{vehicle-to-infrastructure}
\acro{V2V}[V2V]{vehicle-to-vehicle}
\acro{V2X}[V2X]{vehicle-to-everything}
\acro{VNA}[VNA]{vector network analyzer}

\end{acronym}

\title{Multi-Band MIMO Indoor Channel Measurements and Modeling across Sub-6\,GHz, Mid-Band and mmWave Bands under LOS and OLOS Conditions}

\author{Faruk Pasic,~\IEEEmembership{Senior Member,~IEEE,}
        Florian Kiss,~\IEEEmembership{Graduate Student Member,~IEEE},
        Florian Asperger, \\
        Diego Dupleich,
        Stefan Schwarz,~\IEEEmembership{Senior Member,~IEEE} and
        Markus Rupp,~\IEEEmembership{Fellow,~IEEE}
\thanks{
F.~Pasic, F.~Kiss, F.~Asperger, S.~Schwarz and M.~Rupp are with the Institute of Telecommunications, TU Wien, Vienna, Austria.
D.~Dupleich is with the Institute for Information Technology, TU Ilmenau, Ilmenau, Germany.
The work of F.~Asperger has been funded by the Christian Doppler Laboratory for Digital Twin assisted AI for sustainable Radio Access Networks, Institute of Telecommunications, TU Wien.
Part of this work has been submitted to the 21st European Conference on Antennas and Propagation (EuCAP 2027)~\cite{Pasic2027_EuCAP}.}
}

\maketitle

\begin{abstract}
Future wireless communication systems for indoor applications are expected to extend their operating frequencies from sub-6\,GHz to mid-band and \ac{MMW} frequencies to enable higher data rates.
To characterize the differences in propagation behavior across these frequency bands, multi-band channel measurements are essential.
In this work, we conduct double-directional \ac{MIMO} channel measurements to provide a fair comparison of three frequency bands across different indoor propagation scenarios.
Measurements are performed using a 16$\times$16 \ac{MIMO} configuration at center frequencies of 2.55\,GHz, 12.75\,GHz and 25.5\,GHz, with a bandwidth of 400\,MHz, covering both \ac{LOS} and \ac{OLOS} conditions.
Based on the acquired measurement data comprising 20\,000 \acp{CIR}, we investigate and compare key propagation characteristics, including path loss, delay spreads, Rician $K$-factor and azimuth angular spreads.
Furthermore, we extract the specular \acp{MPC} using the \ac{SAGE} algorithm and associate the \acp{MPC} with the physical propagation environment to investigate the frequency dependence of their delays, angular parameters and relative gains.
The results reveal frequency-dependent variations in path-loss characteristics, whereas delay and angular spreads exhibit relatively similar behavior across the three bands, with a limited dependence on carrier frequency. 
The dominant \acp{MPC} exhibit consistent delays and angular characteristics across frequency bands, while weaker components, particularly higher-order reflections, show greater variations in relative strength and detectability. 
These findings highlight the importance of accounting for both the propagation environment and the frequency-dependent contributions of individual \acp{MPC} in multi-band channel characterization.
\end{abstract}


\section{Introduction} \label{sec:introduction}
\IEEEPARstart{G}{lobal} mobile data traffic has reached approximately 150\,exabytes per month and is expected to continue increasing rapidly, reaching around 500\,exabytes per month by 2030~\cite{ericsson2024}.
A significant share of this growth is driven by emerging indoor wireless applications, such as ultra-high-definition video streaming, high-resolution virtual and augmented reality (VR/AR) and environmental monitoring~\cite{Kanhere2025}.
Supporting these applications requires increasingly higher data rates than conventional systems can readily provide within the limited available spectrum below 6\,GHz, commonly associated with \ac{FR1}.
Expanding the spectrum resources available for wireless communication is therefore essential to support future capacity requirements.

One candidate for providing the necessary bandwidth is the \ac{MMW} spectrum, spanning from 24\,GHz to 300\,GHz~\cite{3gpp.38.101-1}.
These frequencies enable access to much wider channel bandwidths than those typically available below 6\,GHz, offering the potential for considerably higher data rates~\cite{Rappaport2013, Pasic2023_mag}.
Designated as \ac{FR2} in \ac{5G} standardization, this frequency range has consequently become a major focus of wireless communications research~\cite{Molisch2025, Hammoud2025_TVT}.
However, exploiting its bandwidth potential requires addressing the distinct propagation characteristics associated with higher carrier frequencies.
According to the Friis free-space propagation model, the isotropic path loss at 25\,GHz is approximately 20\,dB greater than at 2.5\,GHz for the same separation between the transmitter and receiver~\cite{molisch2012wireless}.
Furthermore, the limited diffraction capabilities and greater sensitivity to blockage can make \ac{MMW} links more vulnerable to obstacles such as the human body, thereby affecting coverage and reliability~\cite{Rappaport2017}.

To avoid the propagation limitations of \ac{MMW} systems while providing the growing demand for bandwidth, the mid-band spectrum has emerged as a promising candidate for future wireless communications~\cite{Shakya2024}.
Commonly referred to as \ac{FR3}, the mid-band spectrum covers frequencies between approximately 6\,GHz and 24\,GHz~\cite{3GPP_TR_38_820}. 
Positioned between the established \ac{FR1} and \ac{FR2} bands, \ac{FR3} offers a favorable balance between the extensive coverage associated with \ac{FR1} and the high data rate potential enabled by the wider bandwidths available in \ac{FR2}.
This combination makes \ac{FR3} a promising candidate for future \ac{5G} and \ac{6G} deployments and motivates a more comprehensive characterization of its propagation characteristics~\cite{Kang2024}.
Indoor propagation is particularly relevant to this investigation, as the National Human Activity Pattern Survey estimated that people spend approximately 87\% of their time indoors~\cite{Klepeis2001}.

\subsection{State-of-the-Art}
Several measurement campaigns have investigated mid-band propagation exclusively~\cite{Shakya2024, Shakya2024_Globecom, Richard2025, Serghiou2025, Das2026, Kanhere2025_Globecom, Moraitis2025, Shakya2025, Azim2026}.
However, characterizing propagation at mid-band frequencies alone cannot fully reveal how propagation characteristics evolve across different frequency bands.
Therefore, comparative channel measurements conducted in the mid-band, together with established reference bands such as sub-6\,GHz and \ac{MMW}, under consistent environmental and measurement conditions are essential for systematically assessing frequency-dependent propagation characteristics in indoor environments.

In addition, numerous multi-band indoor measurement-based studies have considered sub-6\,GHz and \ac{MMW} frequencies~\cite{Anderson2004, Koymen2015, DeJong2018, Jiang2020, Pasic2022, Pasic2023, Pasic2025_OJCOMS, Radovic2023}, while fewer studies have investigated mid-band together with \ac{MMW}~\cite{Dupleich2019_indoor}.
However, only a limited number of indoor measurement campaigns have considered all three frequency ranges~\cite{Virk2017, Zhang_G_2021, Huang2016}.
Virk~\textit{et al.}~\cite{Virk2017} conducted multi-frequency channel measurements at 2, 15, 28 and 60\,GHz in an indoor coffee room under both \ac{LOS} and \ac{NLOS} conditions. 
Their analysis shows that the spatial spread of \ac{LOS} channels remains comparable across the investigated frequencies, whereas \ac{NLOS} channels exhibit larger spatial spreads than \ac{LOS} channels. 
Moreover, the propagation paths above 6\,GHz show greater spatial consistency than those below this threshold.
Zhang~\textit{et al.}~\cite{Zhang_G_2021} investigated indoor propagation in a classroom and a hall at 3, 9 and 28\,GHz. 
Their findings indicate that the number of estimated \acp{MPC} and clusters, along with the delay and azimuth spreads, generally increases as the carrier frequency decreases in both environments.
Huang~\textit{et al.}~\cite{Huang2016} characterized indoor channels at 3.5, 6, 14, 23, 26 and 28\,GHz under both \ac{LOS} and \ac{NLOS} conditions. 
Their results show that the \ac{PLE} is close to 2 in \ac{LOS} scenarios, while values between 2.7 and 4.2 are observed under \ac{NLOS} conditions. 
Furthermore, the \ac{RMS} delay spread increases with transmitter--receiver separation, whereas no clear dependence of delay spread on carrier frequency is observed.

Although these measurement campaigns provide valuable baseline data, further investigations are needed to develop reliable and accurate channel models. 
A meaningful comparison of propagation characteristics across frequency bands requires measurement campaigns designed to ensure consistent propagation conditions and comparable measurement configurations.
A key consideration is the use of antennas with comparable radiation patterns across the investigated frequency bands. 
Employing different antenna types, as in~\cite{Virk2017}, may introduce antenna-related effects that complicate the interpretation of frequency-dependent channel characteristics.
In addition, the relative positioning of antenna arrays across frequency bands is an important aspect that is often overlooked. 
Even a displacement of a few centimeters can span several wavelengths at mid-band and \ac{MMW} frequencies, potentially altering small-scale fading behavior and introducing biases into the resulting channel statistics.
Therefore, multi-band measurement campaigns should minimize array-positioning discrepancies across all investigated frequency bands.

\subsection{Contributions}
The main contributions of this paper are summarized as follows:
\begin{itemize}
    \item We conduct double-directional 16$\times$16 \ac{MIMO} channel measurements in an indoor environment at 2.55\,GHz, 12.75\,GHz and 25.5\,GHz, covering the sub-6\,GHz, mid-band and \ac{MMW} frequency ranges, respectively.
    Measurements are performed at 13 receiver positions under both \ac{LOS} and \ac{OLOS} conditions, using a consistent measurement geometry across all frequency bands to ensure repeatability and enable a meaningful comparison of propagation characteristics.    

    \item We provide a comprehensive comparative statistical characterization of the measured channels across the three frequency bands, extending our previous work presented in~\cite{Pasic2027_EuCAP}. 
    The analysis covers path loss, delay-domain characteristics (including \ac{RMS} delay spread and Rician $K$-factor) and angular-domain characteristics (including \ac{RMS} azimuth \ac{AoD} and \ac{AoA} spreads). 
    The results are further compared with the corresponding indoor propagation models and parameter values specified in the \ac{3GPP} standards.
        
    \item  We apply a \ac{HRPE} algorithm to extract the specular \acp{MPC} and their associated delays, angular parameters and complex gains. 
    By associating the dominant components with the physical propagation environment, we investigate the frequency dependence of individual propagation mechanisms and compare the characteristics of first- and second-order reflections across the three frequency bands.

\end{itemize}

\subsection{Organization}
The remainder of this paper is organized as follows.
\cref{sec:measurements} introduces the measurement setup and outlines the procedure for conducting the measurement campaign in an indoor environment.
\cref{sec:channel_analysis} investigates the measured channel characteristics through statistical analysis of the extracted channel parameters.
Finally,~\cref{sec:conclusion} summarizes the main findings and concludes the paper.

\subsection{Notation}
The superscript $\left( \cdot \right)^{\left( \rm b \right)}$ denotes a frequency-band-dependent quantity, with ${\rm b} \in \{ {\rm l}, {\rm m}, {\rm h} \}$.
Here, ${\rm l}$ denotes the lower (sub-6\,GHz) band, ${\rm m}$ denotes the mid-band and ${\rm h}$ denotes the higher (\ac{MMW}) band.
Scalars are represented by cursive lowercase letters $x$, vectors by bold lowercase letters ${\mathbf x}$ and matrices by bold uppercase letters ${\mathbf X}$.
The operator $\otimes$ denotes the Kronecker product.
The operator $\left( \cdot \right) ^{\rm T}$ denotes the transpose, the operator $\left( \cdot \right) ^{\rm H}$ represents Hermitian transpose, while the Euclidean norm is denoted by $\lVert \cdot \rVert$.

\section{Multi-band Channel Measurements} \label{sec:measurements}
This section presents the indoor multi-band \ac{MIMO} channel measurement campaign. 
First, \cref{subsec:setup} details the measurement setup and equipment. 
Subsequently, \cref{subsec:campaign} outlines the measurement scenarios and the procedure adopted to ensure comparable channel measurements across the different frequency bands.

\subsection{Measurement Setup} \label{subsec:setup}

\begin{figure}[t]
	\centering    
    \includegraphics[width=0.8\columnwidth]{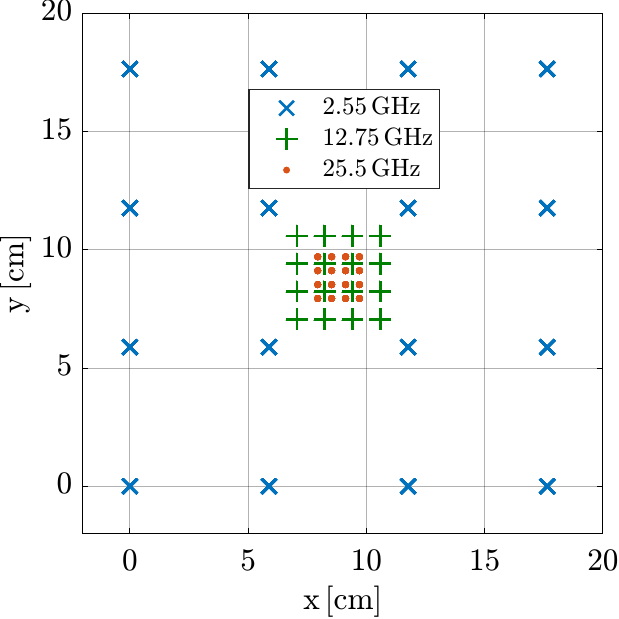}
    \caption{Transmit/receive virtual UPA configurations with identical geometric centers across all three frequency bands.}
    \label{fig:UPA_Configuration}
\end{figure}

\begin{figure}[t]
	\centering    
    \includegraphics[width=\columnwidth]{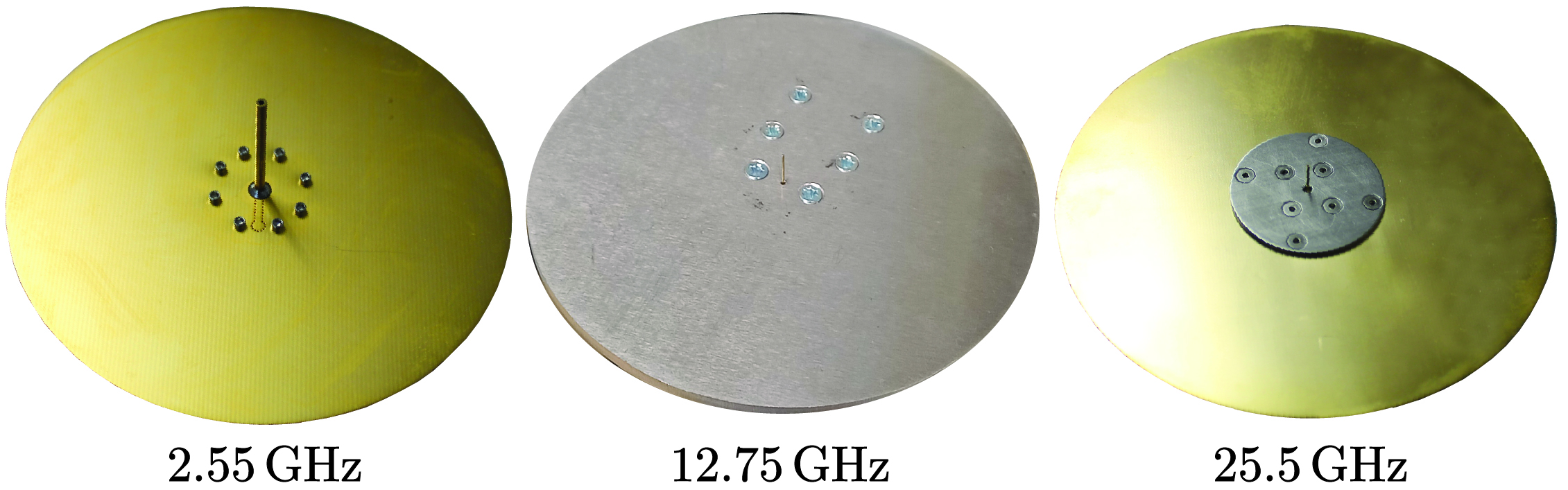}
    \caption{Self-designed monopole antennas operating in the sub-6\,GHz (left), mid-band (middle) and mmWave (right) frequency ranges.}
    \label{fig:antenna_photo}
\end{figure}

Our measurement setup employs 16$\times$16 virtual \ac{MIMO} configuration and covers three different frequency bands: sub-6\,GHz, mid-band and \ac{MMW}.
At the core of the measurement setup is a \ac{VNA} (R\&S ZVA24), which is used to acquire the complex-valued \ac{CTF} of the propagation channel.
At both the transmitter and receiver, the virtual \ac{MIMO} antenna array is realized using a single antenna mounted on a 1.5-meter-high support pole. 
This support pole is attached to a stepper-motor-controlled linear positioner, which moves the antenna along a rectangular grid to synthesize a virtual 4$\times$4 \ac{UPA} in the horizontal plane (see~\cref{fig:UPA_Configuration}).
The virtual \acp{UPA} at the transmitter and receiver share the same geometric center across all frequency bands, enabling a fair comparison of the measured channels~\cite{Pasic2026_iWAT, Pasic2026_ISWCS}.
For each frequency band, a self-designed omnidirectional monopole antenna is used at both the transmitter and receiver (see~\cref{fig:antenna_photo}).
The separation between adjacent virtual antenna elements $\TRx{d}{}{b}$ is set to 0.4\,$\TRx{\lambda}{}{b}$, where $\TRx{\lambda}{}{b}$ denotes the wavelength of the corresponding center frequency.

\begin{figure}[t]
	\centering
	\subfloat{
		\includegraphics[width=\columnwidth]{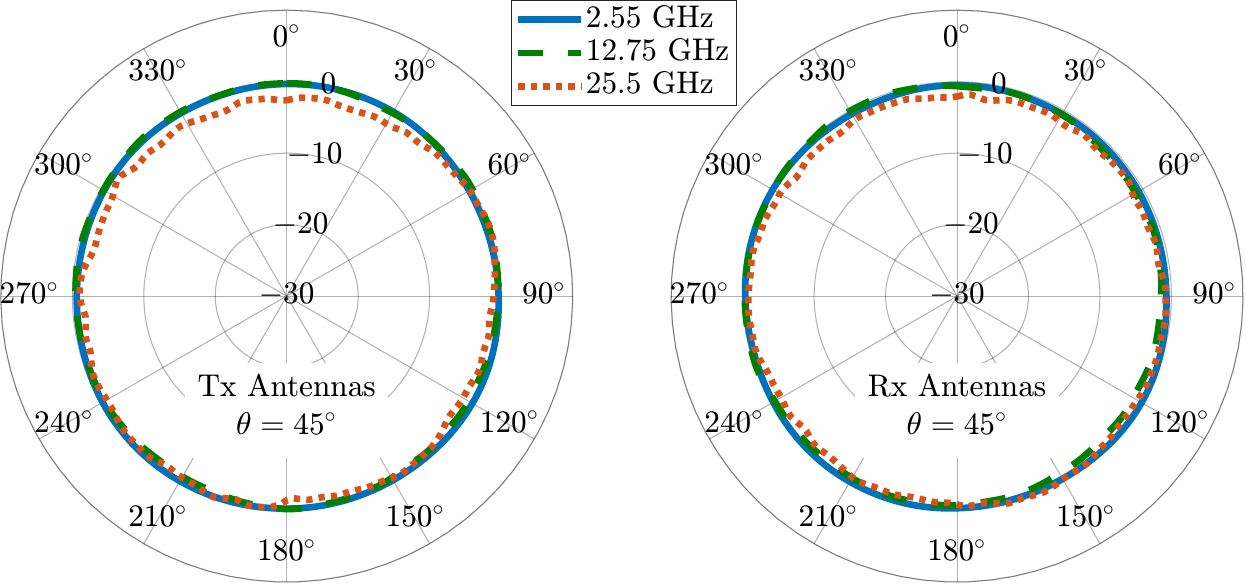}
		\label{fig:antenna_pattern_45deg}
	}
    \\
	\subfloat{
		\includegraphics[width=\columnwidth]{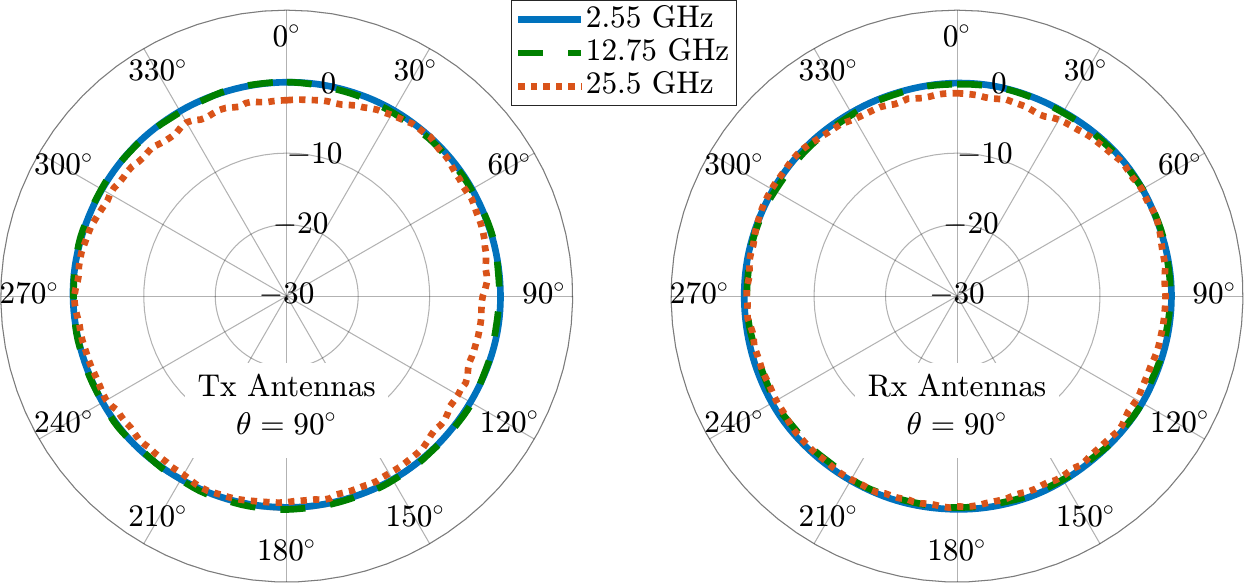}
		\label{fig:antenna_pattern_90deg}
	}
	\caption{The measured antenna patterns exhibit comparable angular characteristics across the three frequency bands. The maximum deviations in magnitude are up to 2.3\,dB at an elevation angle of $\theta=45^\circ$ (top) and up to 2.6\,dB at $\theta=90^\circ$ (bottom). Transmit antenna patterns are shown on the left and receive antenna patterns on the right.}
    \label{fig:antenna_pattern}
\end{figure}

To ensure a fair comparison across the three frequency bands, self-designed monopole antennas with similar radiation patterns are employed at both the transmitter and receiver. 
The antenna radiation patterns are measured in the anechoic chamber at TU Wien~\cite{Pasic2026_iWAT}.
The measured azimuth radiation patterns at elevation angles of $\theta=45^\circ$ and $\theta=90^\circ$ are presented in~\cref{fig:antenna_pattern}.
In the measurement setup, the monopole antennas are oriented vertically (towards the ceiling), corresponding to the elevation angle $\theta=0^\circ$. 
Consequently, $\theta=90^\circ$ represents the azimuth (horizontal) plane.
At $\theta=45^\circ$, the maximum deviation in the magnitude across the bands is approximately 2.3\,dB for the transmit antennas and 1.9\,dB for the receive antennas. 
At $\theta=90^\circ$, the corresponding maximum deviation is approximately 2.6\,dB for the transmit antennas and 1.8\,dB for the receive antennas. 
Despite these minor deviations, the antennas exhibit similar radiation characteristics across the considered frequency bands, thereby supporting a fair comparison of the measured channel properties.
A detailed description of the setup configuration for each frequency band is provided in the following paragraphs.

\begin{figure*}[t]
	\centering
	\subfloat[\textbf{Sub-6\,GHz/Mid-band:} The signal is generated and analyzed directly at a center frequency of either $\TRx{f}{c}{l}=2.55$\,GHz or $\TRx{f}{c}{m}=12.75$\,GHz, and transmitted to and received from the antennas via cables.]{
		\includegraphics[width=2\columnwidth]{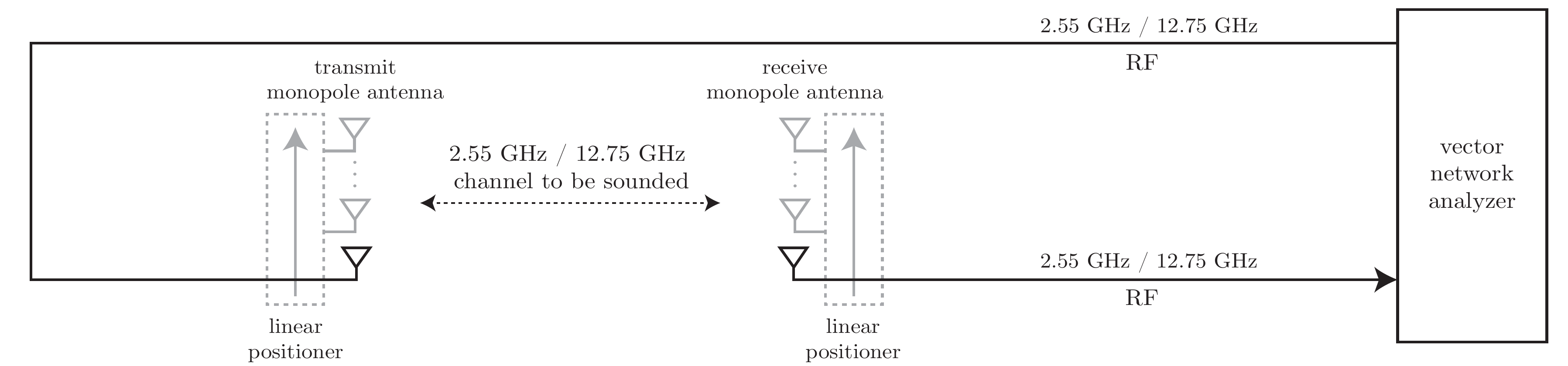}
		\label{fig:hardware_setup_lower_mid_band}
	}
    \\
	\subfloat[\textbf{Millimeter-wave:} The signal is generated and analyzed at an intermediate frequency (IF) of $\TRx{f}{IF}{h}=3.5$\,GHz, up-converted to a center frequency of $\TRx{f}{c}{h}=25.5$\,GHz for transmission and subsequently down-converted at the receiver.]{
		\includegraphics[width=2\columnwidth]{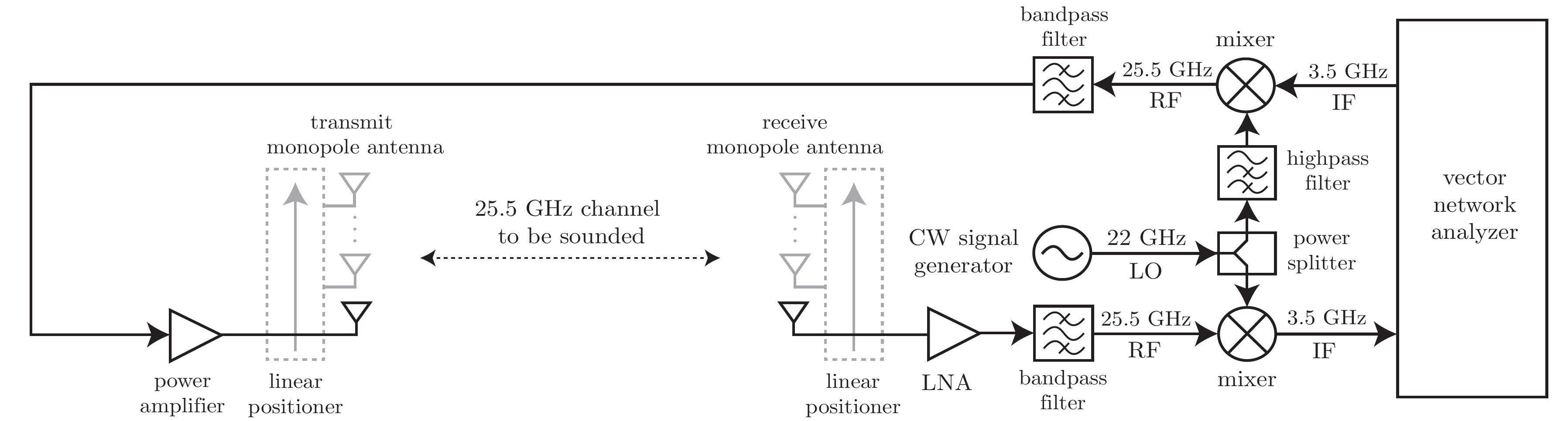}
		\label{fig:hardware_setup_higher_band}
	}
	\caption{Our multi-band measurement setup utilizes linear positioners that move along a rectangular grid in the horizontal plane at both the transmitter and receiver to realize a virtual multi-antenna configuration.}
	\label{fig:block_diagram}
\end{figure*}

\textbf{Sub-6\,GHz/Mid-band:}
For the sub-6\,GHz band and mid-band measurements, the signals are generated and captured directly by the \ac{VNA} at center frequencies of $\TRx{f}{c}{l}=2.55$\,GHz and $\TRx{f}{c}{m}=12.75$\,GHz, as illustrated in~\cref{fig:hardware_setup_lower_mid_band}.
The transmit signal generated by the \ac{VNA} is fed through a coaxial cable to the transmit monopole antenna.
At the receiver, the signal captured by the monopole antenna is routed through a coaxial cable to the \ac{VNA} for acquisition.
For both frequency bands, calibration is performed at the cable connectors immediately before the transmit and receive antennas, thereby shifting the calibration reference planes to the antenna ports.

\textbf{Millimeter-Wave:}
For the \ac{MMW} measurements, direct signal transmission at the desired center frequency is not feasible due to the frequency limitation of the employed \ac{VNA}, which supports signal frequencies only up to 24\,GHz.
Therefore, frequency conversion is employed at both the transmitter and receiver, as illustrated in~\cref{fig:hardware_setup_higher_band}.

At the transmitter, the \ac{IF} signal generated by the \ac{VNA} is up-converted using a mixer, with the \ac{LO} signal being provided by a \ac{CW} signal generator (R\&S SMF100A).
Specifically, an \ac{IF} of $\TRx{f}{IF}{h}=3.5$\,GHz and an \ac{LO} frequency of $\TRx{f}{LO}{h}=22$\,GHz result in a \ac{RF} center frequency of $\TRx{f}{c}{h}=25.5$\,GHz.
The up-converter is implemented using a mixer (Mini-Circuits ZMDB-44H-K+), followed by a bandpass filter (Techniwave TWBF201221A) to suppress unwanted spectral components.
The filtered signal is subsequently amplified using a \ac{PA} (RF-Lambda RFLUPA18G47GC) to compensate for the increased propagation and hardware losses at \ac{MMW} frequencies.
The amplified signal is then fed through a coaxial cable to the transmit monopole antenna.

At the receiver, the signal captured by the monopole antenna is first amplified using an \ac{LNA} (RF-Lambda R24G40GSB) and subsequently filtered using a bandpass filter (Techniwave TWBF201221A). 
The filtered signal is then down-converted using a mixer (Mini-Circuits ZMDB-44H-K+), with the \ac{LO} signal provided by the R\&S SMF100A.
The resulting \ac{IF} signal is finally fed to the \ac{VNA} for acquisition.
Note that the \ac{CW} signal generator provides the \ac{LO} signal for both the up- and down-conversion stages. 
The generated \ac{LO} signal is divided using a power splitter (Mini-Circuits ZC4PD-18263-S+) to provide the two conversion paths.
On the up-conversion path, a high-pass filter (Mini-Circuits ZHSS-11G-S+) is used to suppress undesired coupling of the \ac{IF} transmit and receive signals through the \ac{LO} path.
Finally, a back-to-back calibration is performed by directly connecting the transmitter and receiver through attenuators with a combined attenuation of 53\,dB, thereby removing the effects of the \ac{RF} components in the signal path.

\subsection{Measurement Campaign} \label{subsec:campaign}

\begin{figure}[t]
	\centering
    \includegraphics[width=\columnwidth]{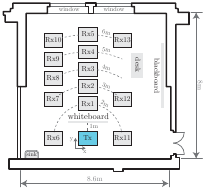}
	\caption{The detailed view of the measured positions with one Tx position and 13 Rx positions.}
	\label{fig:environment}
\end{figure}

\begin{table}[t]
    \centering
 	\caption{Channel Sounding and Processing Parameters}
 	\label{tab:chSoundingParameters}
    \begin{tabular}{rccc}
        \hline
        \textbf{Parameter}                          & \multicolumn{3}{c}{\textbf{Value}} \\ \hline
        Frequency Band                              & \underline{sub-6\,GHz}        & \underline{mid-band}          & \underline{mmWave}         \\
        Carrier Frequency $f_{\rm c}$               & 2.55\,GHz         & 12.75\,GHz        & 25.5\,GHz           \\
        Wavelength $\lambda$                        & 11.76\,cm         & 2.35\,cm          & 1.176\,cm          \\
        Antenna Spacing $d$                         & 0.4\,$\lambda$    & 0.4\,$\lambda$    & 0.4\,$\lambda$          \\     
        UPA Configuration                           & 4$\times$4        & 4$\times$4        & 4$\times$4 \\                   
        Fraunhofer Distance $d_{\rm F}$             & 0.68\,m           & 0.14\,m           & 0.07\,m \\                   
        Bandwidth $B$                               & 400\,MHz          & 400\,MHz          & 400\,MHz            \\
        Number of Frequency Points $N$              & 4000              & 4000              & 4000 \\
        Frequency Spacing $\bigtriangleup f$        & 100\,kHz          & 100\,kHz          & 100\,kHz             \\
        Transmit Power $P_{\rm T}$                  & 15\,dBm           & 15\,dBm           & 15\,dBm \\
        Number of SAGE MPCs $L$                     & 20                & 20                & 20 \\   
        Number of Trial AoDs $L_{\vartheta}$        & 400               & 400               & 400 \\
        Number of Trial AoAs $L_{\varphi}$          & 400               & 400               & 400 \\        
        Delay Resolution $\Delta \tau$              & 2.5\,ns           & 2.5\,ns           & 2.5\,ns            \\        
        Angular Resolution for SAGE                 & 1$^\circ$         & 1$^\circ$         & 1$^\circ$ \\ \hline   
    \end{tabular}
\end{table}

\begin{figure}[t]
	\centering
    \includegraphics[width=\columnwidth]{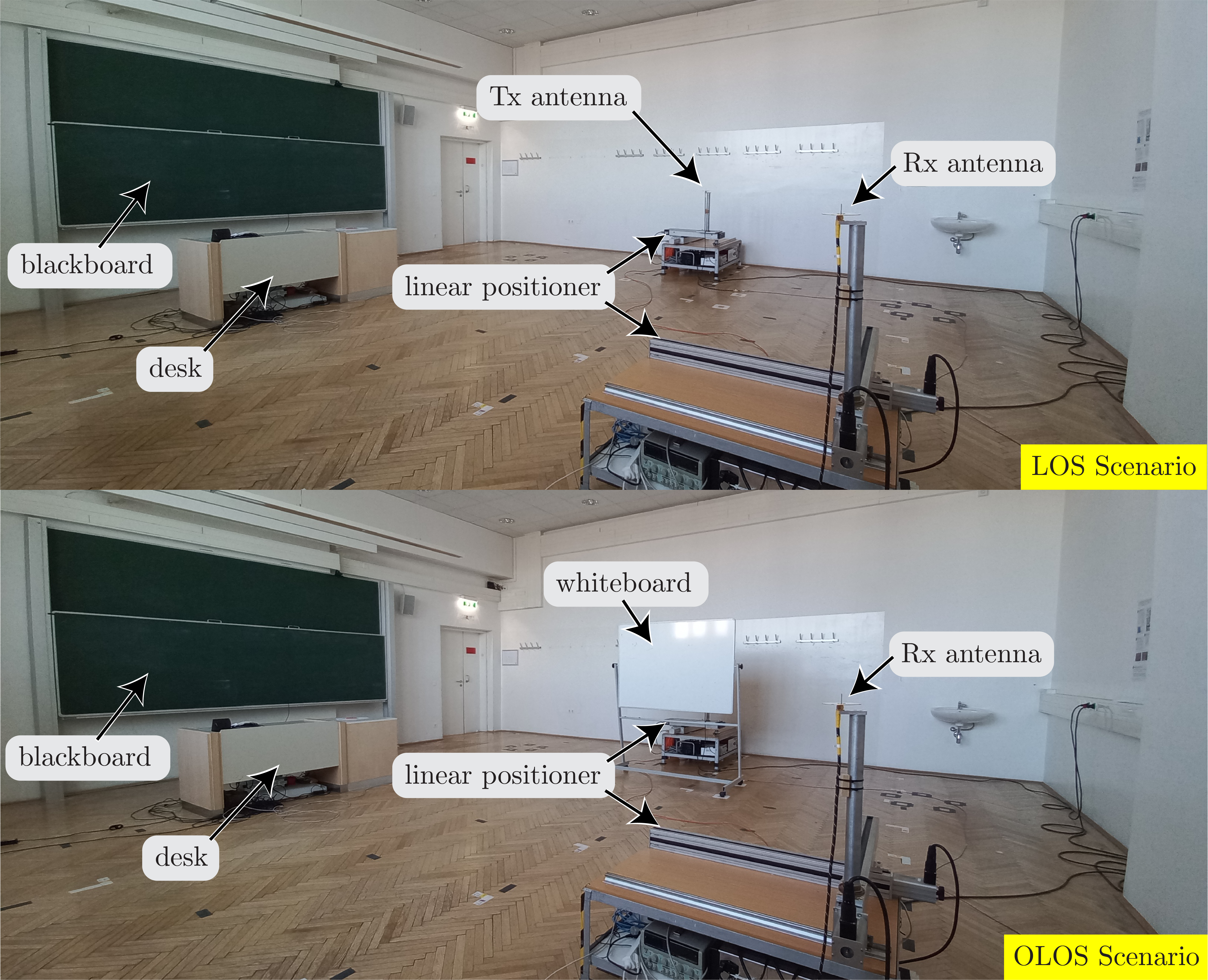}
	\caption{Lecture room under LOS conditions (top) and OLOS conditions with a whiteboard placed between the Tx and Rx (bottom).}
	\label{fig:LOS_OLOS_scenarios}
\end{figure}

Using the measurement setup from~\cref{subsec:setup}, we conduct wireless channel measurements at center frequencies of 2.55\,GHz, 12.75\,GHz and 25.5\,GHz in an indoor lecture room at TU Wien, Vienna, Austria (see~\cref{fig:environment}).
The measurement parameters are summarized in~\cref{tab:chSoundingParameters}.
The \ac{Tx} and \ac{Rx} are positioned at the same height of 1.5\,m, representing a \ac{D2D} communication scenario.
The \ac{Tx} remains fixed throughout the campaign, while the \ac{Rx} is placed at 13 different positions according to the grid shown in~\cref{fig:environment}.
Measurements are carried out under both \ac{LOS} and \ac{OLOS} conditions for \ac{Tx}--\ac{Rx} separations of 2, 3, 4, 5 and 6\,m.
The far-field condition is satisfied for all considered frequency bands, as the \ac{Tx}--\ac{Rx} separations distances exceed the corresponding Fraunhofer distances of the 4$\times$4 \acp{UPA}, as reported in~\cref{tab:chSoundingParameters}.
At each distance, multiple \ac{Tx}--\ac{Rx} position combinations are considered to capture different propagation conditions and shadowing effects within the environment.
For all three frequency bands, the geometric centers of the virtual transmit and receive \acp{UPA} are kept at exactly the same positions, enabling a consistent comparison of the measured channels across frequency bands (see~\cref{fig:environment}).
In the \ac{LOS} scenario, no physical obstruction is present between the \ac{Tx} and \ac{Rx}, while in the \ac{OLOS} scenario, a whiteboard is placed between the \ac{Tx} and \ac{Rx} to introduce an obstruction (see~\cref{fig:LOS_OLOS_scenarios}).
Note that the Rx6 and Rx11 positions are excluded from the \ac{OLOS} measurements, as no blockage is introduced between the \ac{Tx} and \ac{Rx} at these locations.
Since the virtual arrays are synthesized sequentially through mechanical antenna positioning, maintaining a static propagation environment throughout the measurements is essential.
To achieve this, the entire measurement campaign is conducted within a time window during which there is no human presence or movement in the lecture room.

As a result of the measurement campaign, we obtain a \ac{MIMO} \ac{CTF} $\NoLine{H}{b} \SquareBrackets{n} \in \mathbb{C}^{M_{\rm Rx} \times M_{\rm Tx}}$ for each subcarriers (frequency point) $n \in \{ - N/2, \ldots , N/2 - 1 \}$.
The channel coefficient between the $t$-th Tx antenna and the $r$-th Rx antenna is denoted by $\MultiBand{{\rm H}}{r, t}{b} \SquareBrackets{n}$, where $r \in \CurlyBrackets{ 1, \ldots , M_{\rm Rx}}$ and $t \in \CurlyBrackets{ 1, \ldots , M_{\rm Tx}}$.
Note that each measured \ac{CTF} $\NoLine{H}{b} \SquareBrackets{n}$ corresponds to a single Tx-Rx position pair, as illustrated in~\cref{fig:environment}.
For readability, the spatial position indices are omitted in the following sections and introduced explicitly whenever needed.

\section{Comparative Channel Analysis} \label{sec:channel_analysis}
In this section, we present a comparative analysis of the propagation characteristics across the sub-6\,GHz, mid-band and \ac{MMW} frequency bands. 
First, the measurement data post-processing procedure is outlined in~\cref{subsec:post_processing}. 
Next, the large-scale propagation characteristics are investigated through path-loss analysis in~\cref{subsec:pathloss_analysis}, followed by the characterization of the delay domain in~\cref{subsec:delay_dom_analysis} and angular domain in~\cref{subsec:angular_domain_analysis}.
Finally, double-directional channel characterization is performed in~\cref{subsec:extract_MPCs}, where the spatio-temporal parameters of the \acp{MPC} are extracted using a \ac{HRPE} algorithm.

\subsection{Measurement Data Post-Processing} \label{subsec:post_processing}
We first post-process the measured channel data. 
A Hann window is applied to the measured \acp{CTF} $\MultiBand{{\rm H}}{r, t}{b} \SquareBrackets{n}$ to suppress spectral sidelobes, given as
\begin{equation}
    \MultiBand{\widehat{\rm H}}{r, t}{b} \SquareBrackets{n} =
    \MultiBand{{\rm H}}{r, t}{b} \SquareBrackets{n} 
    {\rm G}_{\rm H} \SquareBrackets{n},
	\label{eq:hann_windowing}
\end{equation}
where ${\rm G}_{\rm H} \SquareBrackets{n}$ denotes the Hann window.
The windowed \acp{CTF} $\MultiBand{\widehat{\rm H}}{r, t}{b} \SquareBrackets{n}$ are then transformed into the delay domain using the \ac{IDFT}, yielding the corresponding \acp{CIR} $\MultiBand{\widehat{\rm H}}{r, t}{b} \SquareBrackets{\tau}$, where $\tau$ denotes the corresponding delay bin.
The measured \acp{CIR} contain additive noise, which can bias the estimation of channel characterization parameters. 
To alleviate this effect, we identify and remove the only-noise samples.
The noise floor $\MultiBand{\mathcal{N}}{r,t|{\rm dB}}{b}$ is estimated using the median-based approach described in~\cite{Sousa1994}. 
A noise threshold $\Delta \MultiBand{\mathcal{N}}{{\rm dB}}{b}$ is then applied for all the magnitude values below $\MultiBand{\overline{\mathcal{N}}}{r,t|{\rm dB}}{b} = \MultiBand{\mathcal{N}}{r,t|{\rm dB}}{b} + \Delta \MultiBand{\mathcal{N}}{{\rm dB}}{b}$, as follows:
\begin{equation}
	\MultiBand{\widetilde{{\rm H}}}{r,t}{b} \SquareBrackets{\tau} =
	\begin{cases}
		\MultiBand{\widehat{{\rm H}}}{r,t}{b} \SquareBrackets{\tau}, \quad \text{if } \left| \MultiBand{\widehat{{\rm H}}}{r,t}{b} \SquareBrackets{\tau} \right|^2_{\rm dB} \geq \MultiBand{\overline{\mathcal{N}}}{r,t|{\rm dB}}{b}
		\\
		0, \quad \quad \quad \, \, \, \, \text{else}
	\end{cases}
	\label{eq:noise_thresholding}
\end{equation}
The threshold is set to $\Delta \MultiBand{\mathcal{N}}{{\rm dB}}{b} = 6$\,dB for all measurement scenarios, following one of the thresholding approaches evaluated in~\cite{Dupleich2021}.
Setting a threshold reduces the probability of interpreting noise samples as valid signal components.

\subsection{Path-Loss Analysis} \label{subsec:pathloss_analysis}
Path loss is a fundamental large-scale propagation parameter that quantifies the reduction in received signal power as a function of the transmitter--receiver separation distance~\cite{molisch2012wireless}. 
Its characterization is essential for link-budget calculations, coverage analysis and the development of realistic wireless channel models.

\begin{figure*}[t]
	\centering
	\subfloat{
		\includegraphics[width=\columnwidth]{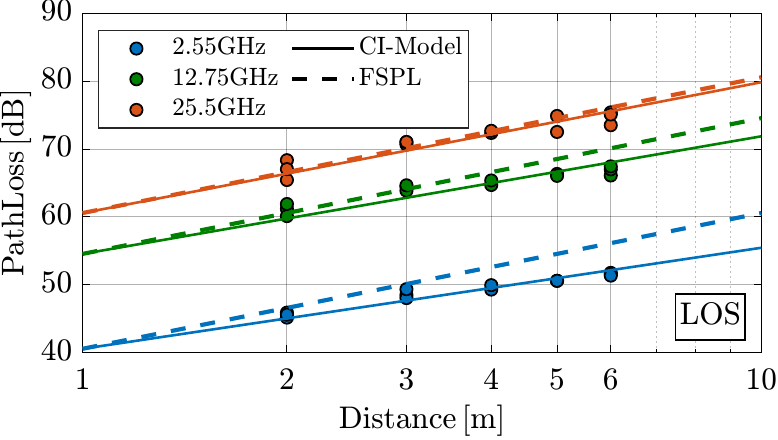}
		\label{fig:pathloss_vs_d_LOS}
	}
	\subfloat{
		\includegraphics[width=\columnwidth]{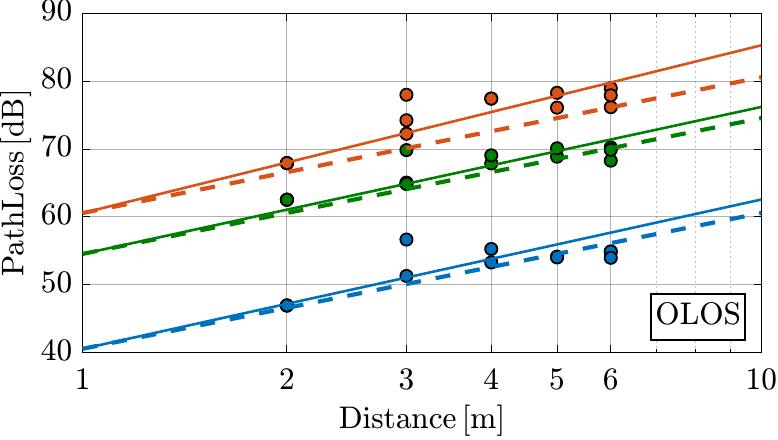}
		\label{fig:pathloss_vs_d_OLOS}
	}
	\caption{Path loss measurements and fitted CI and FSPL models for the LOS (left) and OLOS (right) scenarios, highlighting the increased attenuation associated with partial obstruction. Note that most distance values are represented by only two to three measurement points.}
	\label{fig:pathloss_vs_d}
\end{figure*}

In this work, we employ the empirical \ac{CI} path-loss model~\cite{molisch2012wireless} to characterize the dependence of path loss on propagation distance and carrier frequency.
The \ac{CI} model uses the \ac{FSPL} at a reference distance of 1\,m as a fixed anchor, where the reference path loss depends on the carrier frequency and only the \acf{PLE} needs to be estimated from measurement data using regression fitting.
The model is expressed in the logarithmic domain as~\cite{rappaport2002wireless}
\begin{equation}
    \begin{split}        
        \TRx{\eta}{CI}{b} \NormalBrackets{d, \TRx{f}{c}{b}}
        & = 
        10 \TRx{\alpha}{}{b} \log_{10} \NormalBrackets{d}
        +32.44 \\
        & + 20\log_{10}\NormalBrackets{\TRx{f}{c}{b}}
        + X_{\TRx{\sigma}{}{b}},
    \end{split}
    \label{eq:PL_CI}
\end{equation}
where $\TRx{\eta}{CI}{b}$ denotes the path loss in dB for the corresponding frequency band, $d$ is the transmitter--receiver separation distance in meters, $\TRx{f}{c}{b}$ is the carrier frequency in GHz and $\TRx{\alpha}{}{b}$ represents the \ac{PLE} for the corresponding frequency band. 
The random variable $X_{\TRx{\sigma}{}{b}} \sim \mathcal{N} \NormalBrackets{0, \NormalBrackets{\TRx{\sigma}{}{b} }^2 }$ represents the log-normal shadow fading and is modeled as a zero-mean Gaussian random variable, where $\TRx{\sigma}{}{b}$ represents the standard deviation of shadow fading in dB.
This term captures how the propagation condition affects both the distance-dependent attenuation and the variability around the mean path-loss curve.
Furthermore, it captures large-scale path-loss variations caused by environmental effects such as obstruction and shadowing.

For each measured Rx position, the path loss in dB is calculated as the negative logarithm of the average channel power gain and is given by
\begin{equation}
    \TRx{\widetilde{\eta}}{}{b} = 
    - 10 \log_{10} \NormalBrackets{
	\frac{1}{M_{\rm Tx} M_{\rm Rx} N} 
    \sum\limits_{t=1}^{M_{\rm Tx}}
    \sum\limits_{r=1}^{M_{\rm Rx}} 
    \sum_{n = - \frac{N}{2}}^{\frac{N}{2} - 1}     
    \abs{\MultiBand{{\rm H}}{r, t}{b} \SquareBrackets{n}}^2}
\end{equation}
The measured path loss as a function of distance in the lecture hall, along with the fitted \ac{CI} model and the \ac{FSPL} reference curve, is shown in~\cref{fig:pathloss_vs_d} for both \ac{LOS} and \ac{OLOS} scenarios.
The estimated \ac{CI} model parameters and the corresponding reference values from the \ac{3GPP} channel model~\cite{3gpp.38.901} are summarized in~\cref{tab:evaluatedChannelParameters}.

\renewcommand{\arraystretch}{1.2}
\begin{table*}[hbt!]			
	\caption{Evaluated Channel Parameters}
	\begin{center}
		\label{tab:evaluatedChannelParameters}
		\begin{tabular}{c | c | c c | c c | c c | c c | c c | c }
			\textbf{Band} & \textbf{Scenario} & \multicolumn{2}{c|}{\textbf{Path Loss}} & \multicolumn{4}{c|}{\textbf{Delay-Domain}} & \multicolumn{4}{c|}{\textbf{Angular-Domain}} & \textbf{Reference} \\
			\hline \hline
			& & \multicolumn{2}{c|}{CI-Model} & \multicolumn{2}{c|}{$\log_{10} \NormalBrackets{\sigma_{\tau} / 1\text{s}}$} & \multicolumn{2}{c|}{$\kappa$ [dB]} & \multicolumn{2}{c|}{$\log_{10} \NormalBrackets{\sigma_{\vartheta} / ^\circ}$} &  \multicolumn{2}{c|}{$\log_{10} \NormalBrackets{\sigma_{\varphi} / ^\circ}$} \\
			& & $\alpha$ & $\sigma$ [dB] & Mean & Std. & Mean & Std. & Mean & Std. & Mean & Std. & \\
			\hline
			\multirow{4}{*}{\rotatebox{90}{\textbf{sub-6\,GHz}}}  
                                                  & LOS   & 1.48  & 0.70 & $-$7.82  & 0.06  & 2.30    & 3.22   & 1.61  & 0.06  & 1.60 & 0.04  & Our work \\
                                                  & LOS   & 1.73  & 3    & $-$7.69  & 0.18  & 7       & 4      & 1.60  & 0.18  & 1.67 & 0.18  & 3GPP \\
			                                         & OLOS  & 2.09  & 4.67 & $-$7.74  & 0.06  & $-$3.82 & 5.11   & 1.69  & 0.03  & 1.70 & 0.03 &  Our work \\
                                                  & NLOS  & 3.19  & 8.29 & $-$7.32  & 0.11  & N/A     & N/A    & 1.62  & 0.25  & 1.80 & 0.12 & 3GPP \\
			\hline \hline
			\multirow{4}{*}{\rotatebox{90}{\textbf{mid-band}}}     
                                                  & LOS   & 1.73  & 1.23  & $-$7.83 & 0.05  & 1.29    & 3.63   & 1.65  & 0.05  & 1.62 & 0.03 & Our work \\
                                                  & LOS   & 1.73  & 3     & $-$7.70 & 0.18  & 7       & 4      & 1.60  & 0.18  & 1.56 & 0.25 & 3GPP \\
			                                       & OLOS  & 2.15  & 1.95  & $-$7.82 & 0.07  & $-$3.79 & 6.16   & 1.69  & 0.04  & 1.69 & 0.04 & Our work \\
                                                  & NLOS  & 3.19  & 8.29  & $-$7.49 & 0.16  & N/A     & N/A    & 1.62  & 0.25  & 1.73 & 0.19 & 3GPP \\
            \hline \hline
			\multirow{4}{*}{\rotatebox{90}{\textbf{mmWave}}}      
                                                  & LOS   & 1.92  & 1.17 & $-$7.87 & 0.07  & 3.17     & 3.63   & 1.61  & 0.06  & 1.63 & 0.05 & Our work \\
                                                  & LOS   & 1.73  & 3    & $-$7.70 & 0.18  & 7        & 4      & 1.60  & 0.18  & 1.51 & 0.28 & 3GPP \\
			                                       & OLOS  & 2.45  & 2.28 & $-$7.80 & 0.10  & $-$1.31  & 5.01   & 1.68  & 0.03  & 1.70 & 0.04 & Our work \\   
                                                  & NLOS  & 3.19  & 8.29 & $-$7.57 & 0.19  & N/A      & N/A    & 1.62  & 0.25  & 1.70 & 0.22 & 3GPP \\ 
			\hline \hline
		\end{tabular}
	\end{center}
\end{table*}

For the \ac{LOS} scenario, the estimated \ac{PLE} increases from 1.48 in the sub-6\,GHz band to 1.73 in the mid-band and 1.92 in the \ac{MMW} band. 
The \ac{PLE} across all three frequency bands remains below 2, the \ac{PLE} of \ac{FSPL}. 
This can be attributed to the indoor measurement environment, where the relatively short propagation distances result in less pronounced distance-dependent attenuation than in free-space propagation.
The estimated parameters exhibit both similarities to and deviations from the \ac{3GPP} indoor-office reference model. 
In particular, the mid-band \ac{PLE} closely matches the \ac{3GPP} reference value of 1.73, whereas the low-band estimate is lower and the high-band estimate is higher. 

For the \ac{OLOS} scenario, the estimated \ac{CI} \ac{PLE} increases from 2.09 in the sub-6\,GHz band to 2.15 in the mid-band and 2.45 in the \ac{MMW} band. 
These values are higher than those obtained under \ac{LOS} conditions, indicating stronger distance-dependent attenuation in the presence of partial obstruction. 
Nevertheless, these values remain below the \ac{3GPP} indoor-office \ac{NLOS} reference value of 3.19. 
This difference is consistent with the distinction between partial and complete obstruction, as reflected and diffracted propagation components may continue to contribute to the received signal even when the direct path is obstructed. 

The results demonstrate that the large-scale propagation characteristics measured in the lecture hall are generally consistent with the trends captured by the generic \ac{3GPP} indoor-office reference models, although several differences are observed.
Notably, the measured \ac{PLE} increases with frequency, whereas the \ac{3GPP} indoor-office models assume a frequency-independent \ac{PLE}.
Furthermore, the differences in the measured path-loss characteristics between the considered propagation conditions emphasize the influence of obstruction and blockage, underscoring the importance of distinguishing between \ac{LOS}, \ac{OLOS} and \ac{NLOS} conditions when characterizing indoor radio channels. 
Moreover, the estimated shadow-fading standard deviations are substantially lower than the corresponding \ac{3GPP} reference values, indicating limited residual variability around the fitted path-loss curves within the considered measurement environment. 
This difference may be attributed to the limited distance coverage (due to the relatively small room size) and the employed measurement bandwidth.
In contrast, the \ac{3GPP} reference models are intended to represent a much broader range of indoor environments.

\subsection{Delay-Domain Analysis} \label{subsec:delay_dom_analysis}
In delay-domain analysis, we first derive the \ac{PDP}, which serves as the basis for estimating the \ac{RMS} delay spread and the Rician $K$-factor. 
At each measurement position, the channel is considered locally stationary over the entire measured frequency range and across the complete \ac{MIMO} configuration, including all transmit and receive antenna combinations. 
Accordingly, the \ac{PDP} is obtained by averaging the instantaneous \acp{PDP} over all transmit and receive antenna pairs, as expressed by
\begin{equation}
	\MultiBand{\widetilde{{\rm P}}}{}{b} \SquareBrackets{ \tau } =
	\frac{1}{M_{\rm Tx} M_{\rm Rx}} 
	\sum\limits_{t=1}^{M_{\rm Tx}}
	\sum\limits_{r=1}^{M_{\rm Rx}}
    \abs{\MultiBand{\widetilde{{\rm H}}}{r,t}{b} \SquareBrackets{\tau}}^2.
	\label{eq:pdp}
\end{equation}

First, we investigate the power difference of the first-arriving propagation component between the \ac{LOS} and \ac{OLOS} scenarios, defined as the power difference between the first detected peaks in the corresponding \ac{PDP} $\MultiBand{\widetilde{{\rm P}}}{}{b} \SquareBrackets{ \tau }$.
While the first-arriving component in the \ac{LOS} scenario corresponds to the unobstructed direct propagation path, its counterpart in the \ac{OLOS} scenario represents the earliest detectable contribution despite the obstruction of the geometrical \ac{LOS}.
The resulting power difference ranges from 16\,dB to 18\,dB in the sub-6\,GHz band, 10\,dB to 14\,dB in the mid-band and 12\,dB to 21\,dB in the \ac{MMW} band.
Interestingly, the observed differences do not exhibit a monotonic frequency dependence. 
While the mid-band shows the smallest power reduction, the \ac{MMW} band exhibits the largest maximum difference.
This behavior suggests that the attenuation of the first-arriving component under \ac{OLOS} conditions is not solely determined by the operating frequency but also depends on the specific propagation geometry.
Furthermore, the relatively narrow range of power differences in the sub-6\,GHz band, compared to the wider range observed at \ac{MMW}, suggests that the first-arriving component at higher frequencies may be more sensitive to variations in the propagation geometry and obstruction conditions.
These observations emphasize the importance of accurately modeling blockage effects when characterizing indoor propagation channels across different frequency bands.

Furthermore, the \acp{PDP} are post-processed to enable the subsequent estimation of the \ac{RMS} delay spread and the Rician $K$-factor.
To facilitate a consistent comparison across frequency bands, the resulting $\MultiBand{\widetilde{{\rm P}}}{}{b} \SquareBrackets{ \tau }$ is normalized such that its peak power is set to 0\,dB. 
Furthermore, differences in the measurement equipment result in frequency-dependent \acp{DR}. 
To ensure a common basis for comparison, the same dynamic range of 30\,dB is applied to all frequency bands and measurement scenarios. 
Consequently, \ac{PDP} values falling outside this range are set to zero.

The \ac{RMS} delay spread, denoted by $\sigma_{\tau}^{\NormalBrackets{\rm b}}$, is subsequently obtained from the second central moment of $\MultiBand{\widetilde{{\rm P}}}{}{b} \SquareBrackets{ \tau }$. 
It describes the temporal dispersion of multipath components arriving at the receiver and is inversely related to the channel coherence bandwidth~\cite{molisch1999condensed}. 
The \ac{RMS} delay spread is given by
\begin{equation}
	\sigma_{\tau}^{\NormalBrackets{\rm b}} = 
	\sqrt{ { \sum\limits_{\forall \tau} 
			\tau^{2} 
			\MultiBand{\widetilde{{\rm P}}}{}{b} \SquareBrackets{ \tau }  
			\over 
			\sum\limits_{\forall \tau} 
			\MultiBand{\widetilde{{\rm P}}}{}{b} \SquareBrackets{ \tau }  }  
		- \left( {\sum\limits_{\forall \tau } 
			\tau 
			\MultiBand{\widetilde{{\rm P}}}{}{b} \SquareBrackets{ \tau } 
			\over 
			\sum\limits_{\forall \tau } 
			\MultiBand{\widetilde{{\rm P}}}{}{b} \SquareBrackets{ \tau }  } \right)^2  }.
\end{equation}

In addition to the delay spread, we estimate the Rician $K$-factor to characterize the relative contribution of the dominant propagation component with respect to the diffuse multipath components~\cite{molisch1999condensed}. 
For this purpose, we employ the moment-based estimation approach presented in~\cite{Oestges2010, Pasic2025}, which is derived from the \ac{MoM}~\cite{Greenstein1999}. 

\begin{figure*}[t]
	\centering
	\subfloat{
		\includegraphics[width=0.47\textwidth]{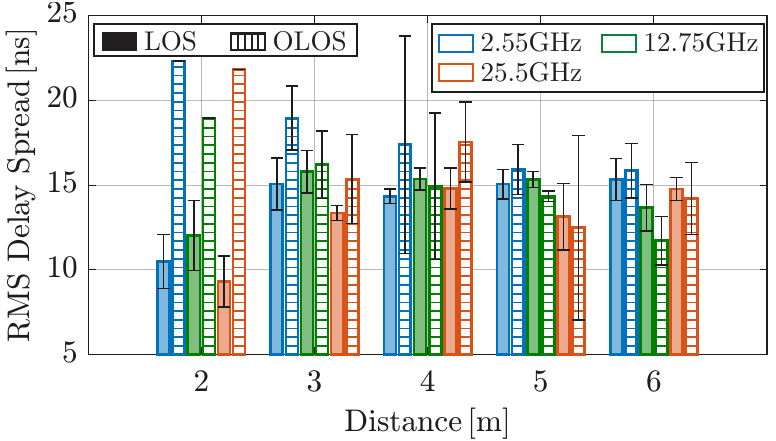}
		\label{fig:RMS_DS_vs_distance}
	}
	\hfill
	\subfloat{
		\includegraphics[width=0.47\textwidth]{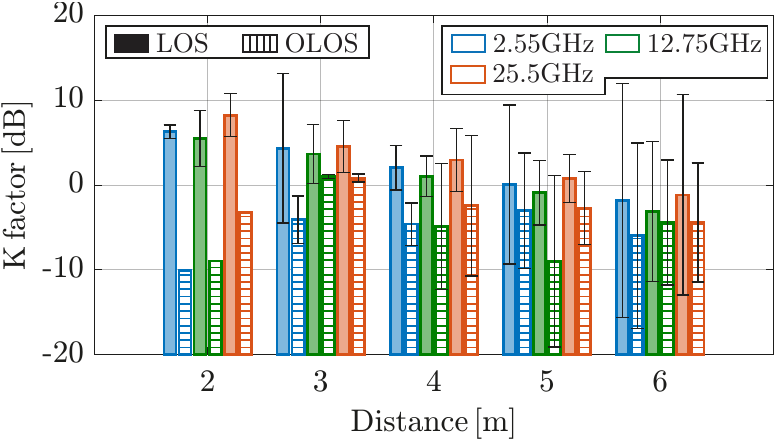}
		\label{fig:K_factor_vs_distance}
	}
	\caption{The \ac{RMS} delay spread (left) and the Rician $K$-factor (right) as a function of the Tx--Rx separation distance. Obstruction generally increases multipath dispersion, resulting in larger delay spreads and lower $K$-factor values, while no consistent frequency-dependent behavior is observed across the three considered bands. }
	\label{fig:RMS_DS_K_factor_vs_distance}
\end{figure*}

\begin{figure*}[t]
	\centering
	\subfloat{
		\includegraphics[width=0.465\textwidth]{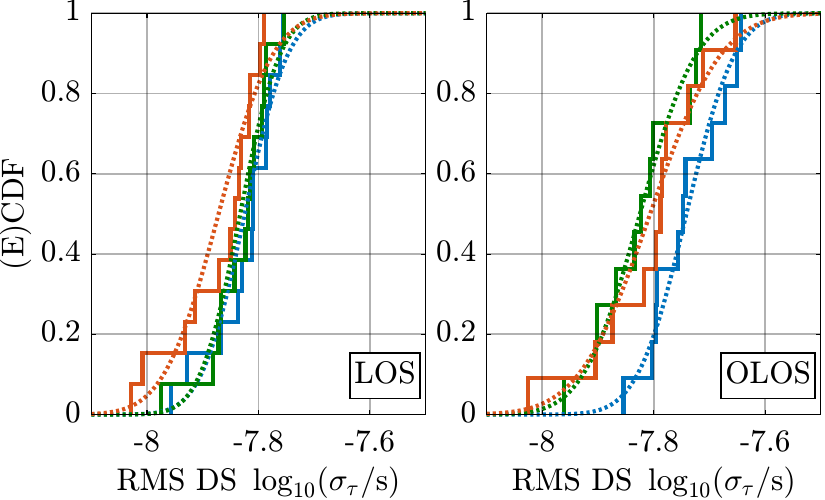}
		\label{fig:ECDF_RMS_DS_LOS_OLOS}
	}
	\hfill
	\subfloat{
		\includegraphics[width=0.475\textwidth]{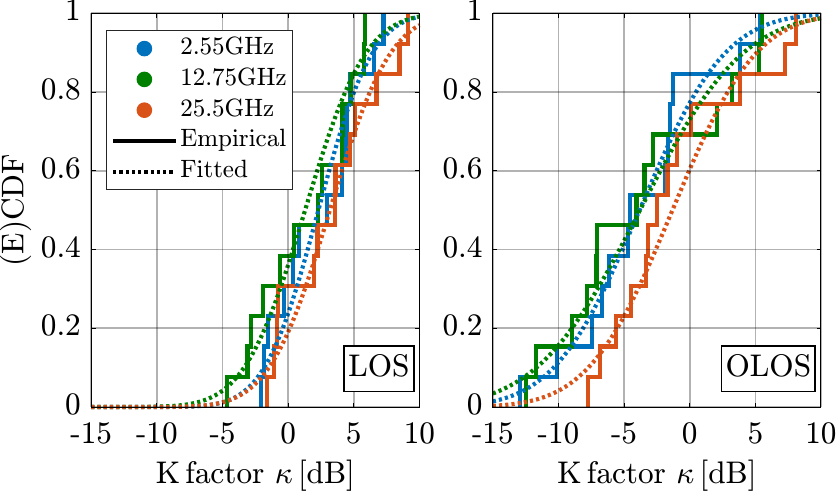}
		\label{fig:ECDF_K_factor_LOS_OLOS} 
	}
	\caption{The empirical \acp{CDF} of the \ac{RMS} delay spread (left) and Rician $K$-factor (right), along with the corresponding fitted distributions.}
	\label{fig:ECDF_RMS_DS_K_factor}
\end{figure*}

We evaluate the \ac{RMS} delay spread and Rician $K$-factor across all measured positions to characterize the temporal dispersion and propagation conditions of the measured channels. 
In~\cref{fig:RMS_DS_K_factor_vs_distance}, we show the mean values of both parameters, together with their standard deviations, as a function of the \ac{Tx}--\ac{Rx} separation distance.

For the \ac{LOS} scenario, the \ac{RMS} delay spread ranges approximately from 9 to 16\,ns, with the lowest values observed at 2\,m. 
With increasing distance, the delay spread generally increases, reaching approximately 13 to 16\,ns. 
However, no consistent distance-dependent trend is observed beyond 2\,m, indicating that the temporal dispersion is influenced by the individual propagation environment.
In contrast, the \ac{OLOS} scenario exhibits higher delay spreads, particularly at shorter distances, with values reaching approximately 22\,ns at 2\,m, indicating increased multipath dispersion due to the obstruction. 
With increasing distance, the delay spread generally decreases, reaching approximately 12 to 16\,ns at 6\,m. 

The Rician $K$-factor provides complementary information about the propagation conditions.
In the \ac{LOS} scenario, the $K$-factor decreases consistently with increasing distance across all frequency bands, from approximately 5 to 8\,dB at 2\,m to $-$3\,dB to $-$1\,dB at 6\,m. 
This indicates a decreasing dominance of the specular component relative to diffuse multipath contributions. 
For the \ac{OLOS} scenario, substantially lower $K$-factor values are observed, ranging approximately from $-$10\,dB to 1\,dB, without a consistent distance-dependent trend.

Comparing the two propagation scenarios, the results consistently demonstrate the impact of obstruction on the channel characteristics. 
The \ac{OLOS} scenario generally exhibits larger delay spreads and substantially lower $K$-factor values than the \ac{LOS} scenario. 
Despite these differences between propagation scenarios, relatively similar values are observed across the three frequency bands, with no consistent frequency-dependent behavior.

Furthermore, we characterize the complete measurement dataset and derive statistical channel parameterizations for each propagation scenario and frequency band. 
In~\cref{fig:ECDF_RMS_DS_K_factor}, we show the empirical \acp{CDF} of the \ac{RMS} delay spread and Rician $K$-factor across all measured positions, separately for \ac{LOS} and \ac{OLOS} scenarios, together with the corresponding fitted distributions.
To obtain a statistical representation consistent with \ac{3GPP}, the logarithmic \ac{RMS} delay spread, $\log_{10}\NormalBrackets{\sigma_{\tau}/1\mathrm{s}}$, is fitted using a Gaussian distribution, resulting in a lognormal distribution of the delay spread itself. 
Similarly, the $K$-factor values expressed in dB are fitted using a Gaussian distribution. 
The corresponding mean and standard deviation parameters are summarized in \cref{tab:evaluatedChannelParameters}, together with the reference parameters from the \ac{3GPP} indoor-office channel model~\cite{3gpp.38.901}.

For the \ac{LOS} scenario, the fitted mean logarithmic delay spread decreases slightly with increasing frequency, from $-$7.82 (15.13\,ns) at 2.55\,GHz to $-$7.83 (14.79\,ns) at 12.75\,GHz and to $-$7.87 (13.48\,ns) at 25.5\,GHz.
Although these values are slightly below the corresponding \ac{3GPP} reference values of approximately $-$7.70 (19.95\,ns) and $-$7.69 (20.41\,ns), they indicate generally similar delay spread characteristics.
For the \ac{OLOS} scenario, the fitted mean logarithmic delay spread ranges from $-$7.74 (18.19\,ns) at 2.55\,GHz to $-$7.82 (15.13\,ns) at 12.75\,GHz and $-$7.81 (15.84\,ns) at 25.5\,GHz. 
These values remain consistently below the corresponding \ac{3GPP} \ac{NLOS} reference values, which decrease from $-$7.32 (47.86\,ns) at 2.55\,GHz to $-$7.49 (32.35\,ns) at 12.75\,GHz and $-$7.57 (26.91\,ns) at 25.5\,GHz. 
This difference is expected, as the measured \ac{OLOS} condition, characterized by a local obstruction, does not necessarily correspond to the more general \ac{NLOS} propagation condition assumed by \ac{3GPP}.
In general, both measured scenarios exhibit a slight reduction in mean delay spread with increasing frequency, consistent with the frequency-dependent trend observed in the \ac{3GPP} reference models.
Regarding the standard deviation given in~\cref{tab:evaluatedChannelParameters}, the measured values are considerably smaller than their corresponding \ac{3GPP} reference values.
We attribute this effect to the relatively limited spatial and distance coverage of the measurement campaign, compared with the broader range of propagation environments represented by the \ac{3GPP} models.

For the Rician $K$-factor, the fitted mean values in the \ac{LOS} scenario are 2.30\,dB (sub-6\,GHz), 1.29\,dB (mid-band) and 3.17\,dB (\ac{MMW}).
These values are noticeably lower than the constant mean value of 7\,dB assumed by the \ac{3GPP} model, indicating a less dominant specular component in our measurements.
In the \ac{OLOS} scenario, the fitted mean $K$-factor values are considerably lower than in the \ac{LOS} scenario, with $-$3.82\,dB (sub-6\,GHz), $-$3.79\,dB (mid-band) and $-$1.31\,dB (\ac{MMW}). 
This reduction compared to the \ac{LOS} scenario reflects the weakening of the dominant propagation component due to the obstruction.
Despite a slight deviation in the mid-band reported in~\cref{tab:evaluatedChannelParameters}, the mean $K$-factor generally increases with frequency in both \ac{LOS} and \ac{OLOS} scenarios.
This frequency-dependent behavior differs from the \ac{3GPP} model, which assumes a frequency-independent mean $K$-factor. 
Regarding the standard deviation, the fitted values in the \ac{LOS} scenario range from 3.22\,dB to 3.63\,dB, remaining close to the \ac{3GPP} reference value of 4\,dB and thus indicating a similar degree of variation around the mean. 
In contrast, the fitted standard deviations in the \ac{OLOS} scenario are higher, ranging from 5.01\,dB to 6.16\,dB, indicating greater variability in the relative strength of the dominant propagation component across the measured positions.

\subsection{Angular-Domain Analysis} \label{subsec:angular_domain_analysis}
We additionally compare the channel characteristics in the azimuth domain.
To investigate the angular characteristics of the measured channels, we employ the Bartlett beamformer~\cite{Trees2002}. 
We first arrange the channel coefficients across all subcarriers and transmit--receive antenna pairs from $\Estimate{H}{b} \SquareBrackets{n} \in \mathbb{C}^{M_{\rm Rx} \times M_{\rm Tx}}$ into a single matrix $\BarX{H}{b} \in \mathbb{C}^{M_{\rm Tx} M_{\rm Rx} \times N }$.
The sample covariance matrix is subsequently obtained using~\cite{Krim1996}
\begin{equation}
	\Estimate{C}{b} =
	\frac{1}{N}
	\BarX{H}{b}
	\NormalBrackets{ \BarX{H}{b} }^{\rm H}.
\end{equation}
For each pair of trial azimuth angles, $\vartheta_{\rm tr}$ and $\varphi_{\rm tr}$, corresponding to the \ac{AoD} and \ac{AoA}, respectively, the two-dimensional Bartlett spatial spectrum is defined as
\begin{equation}
	P_{\vartheta, \varphi}^{\rm \left( b \right)} \NormalBrackets{ \vartheta_{\rm tr}, \varphi_{\rm tr} } = 
	\frac{\NormalBrackets{ \TRx{\mathbf{a}}{}{b} \NormalBrackets{ \vartheta_{\rm tr}, \varphi_{\rm tr} } } ^{\rm H}
		\Estimate{C}{b} \, \, 
		\TRx{\mathbf{a}}{}{b} \NormalBrackets{\vartheta_{\rm tr}, \varphi_{\rm tr} }}
	{ \NormalBrackets{\TRx{\mathbf{a}}{}{b} \NormalBrackets{ \vartheta_{\rm tr}, \varphi_{\rm tr} } } ^{\rm H}
		\TRx{\mathbf{a}}{}{b} \NormalBrackets{ \vartheta_{\rm tr}, \varphi_{\rm tr} } },
\end{equation}
where
\begin{equation}
    \TRx{\mathbf{a}}{}{b} \NormalBrackets{ \vartheta_{\rm tr}, \varphi_{\rm tr} } =
    \SquareBrackets{\TRx{\mathbf{a}}{Tx}{b} \NormalBrackets{ \vartheta_{\rm tr} }}^{*} 
    \otimes
    \TRx{\mathbf{a}}{Rx}{b} \NormalBrackets{ \varphi_{\rm tr} }
	\label{eq:total_steering_vector}    
\end{equation}
represents the total steering vector.
The trial angles are sampled over the interval $\SquareBrackets{ -180^\circ, 180^\circ}$, with $L_{\vartheta_{\rm tr}}$ and $L_{\varphi_{\rm tr}}$ angular samples for \ac{AoD} and \ac{AoA}, respectively.
For the considered planar arrays, the transmit and receive steering vectors are expressed as
\begin{align}
    \TRx{\mathbf a}{Tx}{b} \NormalBrackets{ \vartheta_{\rm tr}}
    &=
    \TRx{\mathbf a}{y}{b} \NormalBrackets{  \vartheta_{\rm tr}}
    \otimes
    \TRx{\mathbf a}{x}{b} \NormalBrackets{  \vartheta_{\rm tr}},
    \\
    \TRx{\mathbf a}{Rx}{b} \NormalBrackets{ \varphi_{\rm tr}}
    &=
    \TRx{\mathbf a}{y}{b} \NormalBrackets{ \varphi_{\rm tr}}
    \otimes
    \TRx{\mathbf a}{x}{b} \NormalBrackets{ \varphi_{\rm tr}}.
\end{align}
The steering vectors along the individual array dimensions are defined as
\begin{align}
    \TRx{\mathbf{a}}{x}{b} \NormalBrackets{ \cdot }
    &=
    \begin{bmatrix}
        1 &
        e^{{\rm j} \TRx{\psi}{x}{b} \NormalBrackets{ \cdot }  } &
        \cdots &
        e^{{\rm j} \NormalBrackets{M_{\rm x}-1} \TRx{\psi}{x}{b} \NormalBrackets{ \cdot } }
    \end{bmatrix}^{\rm T},
    \\
    \TRx{\mathbf{a}}{y}{b} \NormalBrackets{ \cdot }
    &=
    \begin{bmatrix}
        1 &
        e^{{\rm j} \TRx{\psi}{y}{b} \NormalBrackets{ \cdot }  } &
        \cdots &
        e^{{\rm j} \NormalBrackets{M_{\rm y}-1} \TRx{\psi}{y}{b} \NormalBrackets{ \cdot } }
    \end{bmatrix}^{\rm T},
\end{align}
with the corresponding phase increments given by
\begin{align}
    \TRx{\psi}{x}{b} \NormalBrackets{ \cdot }
    &=
    2\pi \frac{\TRx{d}{}{b}}{\TRx{\lambda}{}{b}} \cos\NormalBrackets{ \cdot },
    \\
    \TRx{\psi}{y}{b} \NormalBrackets{ \cdot }
    &=
    2\pi \frac{\TRx{d}{}{b}}{\TRx{\lambda}{}{b}} \sin\NormalBrackets{ \cdot },
\end{align}
where $M_{\rm x}$ and $M_{\rm y}$ denote the numbers of antenna elements along the respective array dimensions.
Finally, the marginal \acp{PAS} for \ac{AoD} and \ac{AoA} are obtained by summing the two-dimensional spectrum over the corresponding angular dimension:
\begin{align}
    P_{\vartheta}^{\rm \left( b \right)} \NormalBrackets{ \vartheta_{\rm tr} } 
    &=
    \sum\limits_{\forall \varphi_{\rm tr}} 
    P_{\vartheta, \varphi}^{\rm \left( b \right)} \NormalBrackets{ \vartheta_{\rm tr}, \varphi_{\rm tr} }
    \\
    P_{\varphi}^{\rm \left( b \right)} \NormalBrackets{ \varphi_{\rm tr} } 
    &=
    \sum\limits_{\forall \vartheta_{\rm tr}} 
    P_{\vartheta, \varphi}^{\rm \left( b \right)} \NormalBrackets{ \vartheta_{\rm tr}, \varphi_{\rm tr} }
\end{align}

Based on the estimated marginal \acp{PAS}, we determine the \ac{RMS} angular spreads for \ac{AoD} and \ac{AoA}. 
These parameters quantify the angular dispersion of the multipath components and provide an indication of the spatial selectivity of the propagation channel~\cite{molisch2012wireless}. 
The corresponding \ac{RMS} angular spreads are calculated as~\cite{Fleury2000}
\begin{align}
	\sigma_{\vartheta}^{\NormalBrackets{\rm b}} & = 
	\sqrt{ { \sum\limits_{\forall \vartheta_{\rm tr}} 
			\abs{e^{{\rm j} \vartheta_{\rm tr}} - \mu^{\rm \left( b \right)}_{\vartheta}}^{2} 
			P_{\vartheta}^{\rm \left( b \right)} \NormalBrackets{ \vartheta_{\rm tr} }  
			\over 
			\sum\limits_{\forall \vartheta_{\rm tr}} 
			P_{\vartheta}^{\rm \left( b \right)} \NormalBrackets{ \vartheta_{\rm tr} }   }   },
            \label{eq:rms_angular_spread_aod}
            \\
	\sigma_{\varphi}^{\NormalBrackets{\rm b}} & = 
	\sqrt{ { \sum\limits_{\forall \varphi_{\rm tr}} 
			\abs{e^{{\rm j} \varphi_{\rm tr}} - \mu^{\rm \left( b \right)}_{\varphi}}^{2} 
			P_{\varphi}^{\rm \left( b \right)} \NormalBrackets{ \varphi_{\rm tr} }  
			\over 
			\sum\limits_{\forall \varphi_{\rm tr}} 
			P_{\varphi}^{\rm \left( b \right)} \NormalBrackets{ \varphi_{\rm tr} }   }   },
	\label{eq:rms_angular_spread_aoa}            
\end{align}
with the mean angles given by
\begin{align}
    \mu^{\rm \left( b \right)}_{\vartheta} & = 
    \frac{\sum\limits_{\forall \vartheta_{\rm tr}} 
			e^{{\rm j} \vartheta_{\rm tr}}
			P_{\vartheta}^{\rm \left( b \right)} \NormalBrackets{ \vartheta_{\rm tr} }}
            {\sum\limits_{\forall \vartheta_{\rm tr}} 
			P_{\vartheta}^{\rm \left( b \right)} \NormalBrackets{ \vartheta_{\rm tr} }}, 
            \\
    \mu^{\rm \left( b \right)}_{\varphi} & =  
    \frac{\sum\limits_{\forall \varphi_{\rm tr}} 
			e^{{\rm j} \varphi_{\rm tr}}
			P_{\varphi}^{\rm \left( b \right)} \NormalBrackets{ \varphi_{\rm tr} }}
            {\sum\limits_{\forall \varphi_{\rm tr}} 
			P_{\varphi}^{\rm \left( b \right)} \NormalBrackets{ \varphi_{\rm tr} }}.            
\end{align}

\begin{figure*}[t]
	\centering
	\subfloat{
		\includegraphics[width=0.47\textwidth]{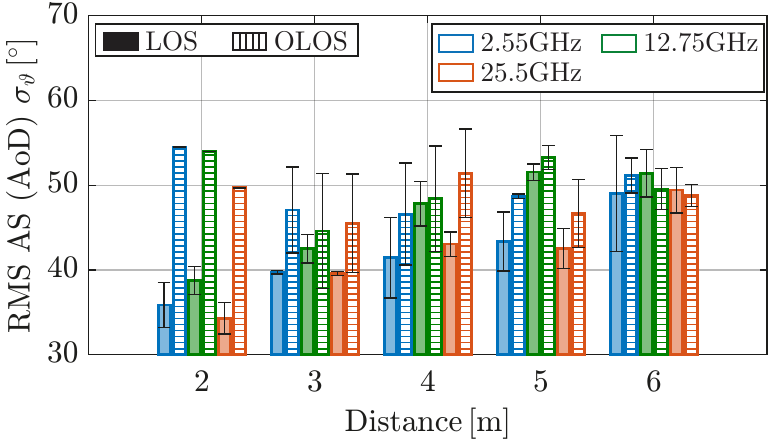}
		\label{fig:RMS_AS_AoD_vs_distance}
	}
	\hfill
	\subfloat{
		\includegraphics[width=0.47\textwidth]{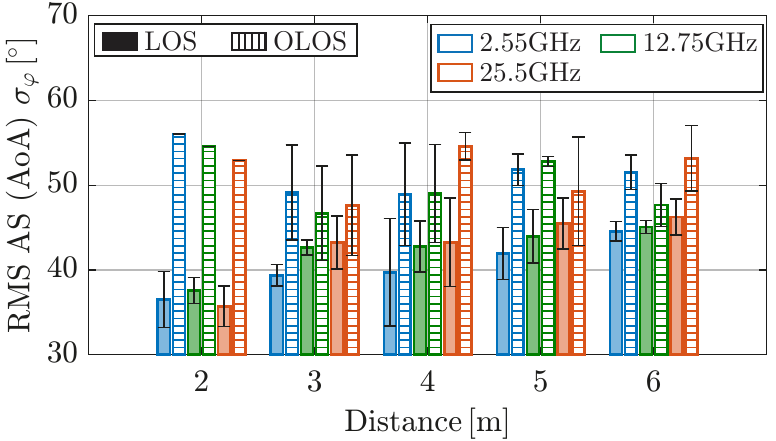}
		\label{fig:RMS_AS_AoA_vs_distance}
	}
	\caption{The RMS angular spreads (AS) for AoD (left) and AoA (right) versus the Tx--Rx separation distance for the three considered frequency bands. The LOS scenario exhibits an overall increase in angular spreads with distance, whereas the OLOS scenario shows larger spreads at shorter distances, followed by a general decrease.}
	\label{fig:RMS_AS_vs_distance}
\end{figure*}

We evaluate the \ac{RMS} angular spreads for \ac{AoD} and \ac{AoA} across all measured positions to characterize the spatial dispersion of the measured channels. In~\cref{fig:RMS_AS_vs_distance}, we present the mean values of both angular spreads, together with their standard deviations, as a function of the \ac{Tx}--\ac{Rx} separation distance.
For the \ac{LOS} scenario, both angular spreads generally increase with distance. 
At 2\,m, they range from approximately 34$^\circ$ to 39$^\circ$, increasing to approximately 45$^\circ$ to 51$^\circ$ at 6\,m.
However, some fluctuations are observed, indicating that the angular dispersion is also influenced by the specific propagation environment.
In contrast, the \ac{OLOS} scenario exhibits larger angular spreads, particularly at shorter distances, reaching approximately 50$^\circ$ to 56$^\circ$ at 2\,m. 
With increasing distance, the angular spreads for both \ac{AoD} and \ac{AoA} generally decrease, especially between 2 and 3\,m, followed by some fluctuations at larger distances. 
This behavior indicates increased angular dispersion due to obstruction.
Comparing \ac{AoD} and \ac{AoA} spreads, both exhibit similar trends, although \ac{AoD} spreads generally show a stronger increase with distance in the \ac{LOS} scenario, while the two spreads are more comparable in the \ac{OLOS} scenario. 
Despite the differences between the propagation scenarios, similar values are observed across the three frequency bands, with no consistent frequency-dependent behavior.

\begin{figure*}[t]
	\centering
	\subfloat{
		\includegraphics[width=0.47\textwidth]{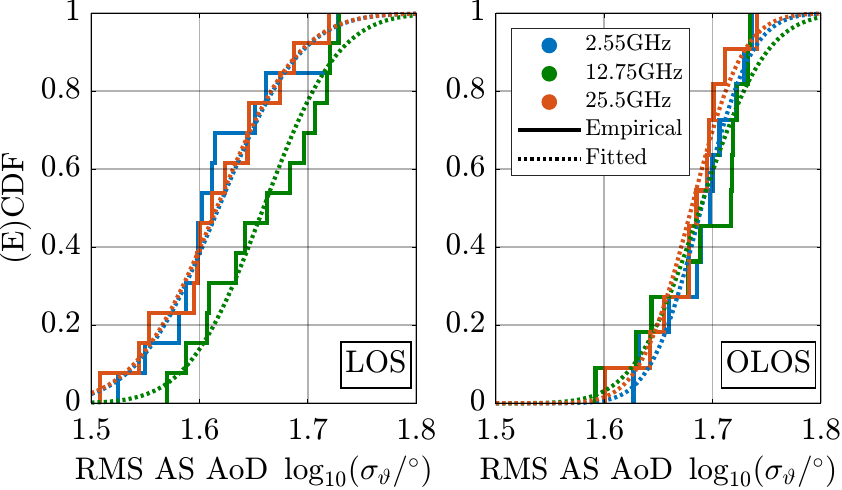}
		\label{fig:ECDF_RMS_AS_AoD_LOS_OLOS}
	}
	\hfill
	\subfloat{
		\includegraphics[width=0.47\textwidth]{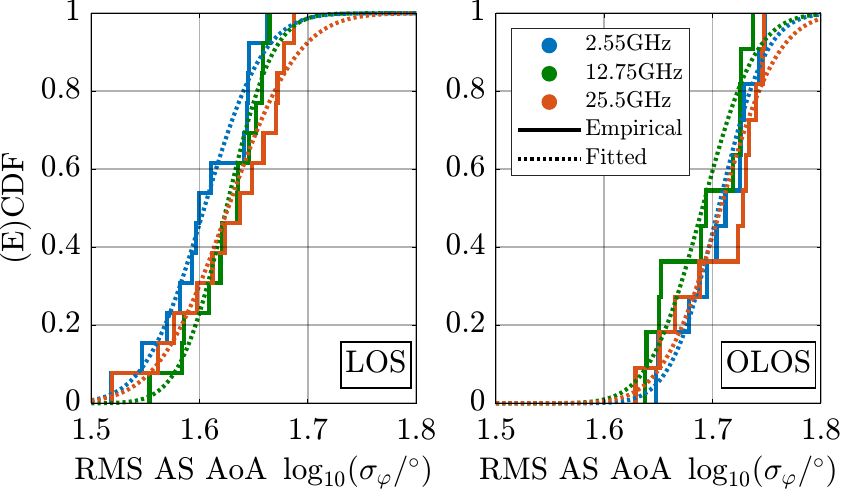}
		\label{fig:ECDF_RMS_AS_AoA_LOS_OLOS} 
	}  
	\caption{The empirical \acp{CDF} of the \ac{RMS} angular spread for AoD (left) and AoA (right), along with the corresponding fitted distributions.}
	\label{fig:ECDF_RMS_AS}
\end{figure*}

Furthermore, we characterize the complete measurement dataset and derive statistical channel parameterizations for each propagation scenario and frequency band. In~\cref{fig:ECDF_RMS_AS}, we show the empirical \acp{CDF} of the \ac{RMS} angular spreads across all measured positions, together with the corresponding fitted distributions. 
Following the \ac{3GPP} methodology, the logarithmic angular spreads, $\log_{10}\NormalBrackets{\sigma_{\vartheta}/^\circ}$ and $\log_{10}\NormalBrackets{\sigma_{\varphi}/^\circ}$, are fitted using Gaussian distributions, resulting in lognormal distributions of the angular spreads themselves. 
The corresponding mean and standard deviation parameters are summarized in~\cref{tab:evaluatedChannelParameters}, alongside the reference values from the \ac{3GPP} indoor-office channel model~\cite{3gpp.38.901}.

For the \ac{LOS} scenario, the fitted mean logarithmic \ac{AoD} spread ranges from 1.61 (41$^\circ$) to 1.65 (45$^\circ$), slightly exceeding the constant \ac{3GPP} reference value of 1.60 (40$^\circ$). 
For \ac{AoA}, the measured values range from 1.60 (40$^\circ$) to 1.63 (43$^\circ$), showing only a slight increase with frequency. 
In contrast, the \ac{3GPP} values decrease from 1.67 (47$^\circ$) at 2.55\,GHz to 1.51 (32$^\circ$) at 25.5\,GHz. 
Despite these differences in frequency dependence, the measured values remain generally similar to the corresponding \ac{3GPP} predictions.

For the \ac{OLOS} scenario, the fitted mean logarithmic spreads are similarly consistent across frequency, ranging from 1.68 to 1.69 (48$^\circ$ to 49$^\circ$) for \ac{AoD} and from 1.69 to 1.70 (49$^\circ$ to 50$^\circ$) for \ac{AoA}. 
Compared with the \ac{3GPP} \ac{NLOS} reference, the measured \ac{AoD} spreads are larger than the reference value of 1.62 (42$^\circ$).
Conversely, the measured \ac{AoA} spreads are smaller than the corresponding \ac{3GPP} values, which range from 1.70 to 1.80 (51$^\circ$ to 63$^\circ$).
The difference between the measured \ac{AoD} and \ac{AoA} spreads is relatively small, with their equivalent values differing by only approximately 1$^\circ$ to 2$^\circ$ across all frequency bands. 
This indicates similar angular dispersion at the transmitter and receiver, despite the presence of obstruction.

In general, obstruction leads to consistently larger angular spreads, increasing the equivalent mean angular spreads by approximately 5$^\circ$ to 10$^\circ$ compared with the \ac{LOS} scenario. 
Furthermore, despite the different propagation characteristics at the considered frequencies, the overall spatial characteristics remain similar, with only minor variations reflecting frequency-specific propagation effects.
Regarding the standard deviations reported in~\cref{tab:evaluatedChannelParameters}, the measured values generally exhibit considerably smaller values than the \ac{3GPP} reference values, indicating more concentrated angular spread distributions due to limited spatial extent of the considered scenario. 

\subsection{Extracting Specular Multi-Path Components} \label{subsec:extract_MPCs}
Furthermore, we perform double-directional channel characterization by extracting the spatio-temporal parameters of the \acp{MPC} from the processed \acp{CTF} using a \ac{HRPE} algorithm. 
Several algorithms for \ac{MPC} parameter estimation have been proposed in the literature, including \ac{EM}~\cite{Feder1988}, \ac{SAGE}~\cite{Fessler1994, Fleury1999}, CLEAN~\cite{Vaughan1999} and RIMAX~\cite{Sangodoyin2018}.
In this work, we employ the \ac{SAGE} algorithm and follow the parameter estimation procedure described in~\cite{Fleury1999}.  

The measured and processed \acp{CTF} are modeled as a superposition of specular \acp{MPC} and additive noise. 
We assume that the geometrical propagation parameters of the \acp{MPC} remain constant during the measurement period. 
Under the far-field assumption, each specular path is represented by a plane wave and characterized by its propagation delay $\tau$, azimuth \ac{AoD} $\vartheta$ and azimuth \ac{AoA} $\varphi$, and complex path gain $\gamma$. 
Accordingly, the parameter vector associated with the $\ell$-th path in the frequency band $b$ is defined as
\begin{equation}
    \Theta_\ell^{\NormalBrackets{ \rm b}} = 
    \SquareBrackets{
        \tau_\ell^{\NormalBrackets{ \rm b}}, 
        \varphi_\ell^{\NormalBrackets{ \rm b}},
        \vartheta_\ell^{\NormalBrackets{ \rm b}}, 
        \gamma_\ell^{\NormalBrackets{ \rm b}}}.    
\end{equation}
The resulting frequency-domain \ac{MIMO} channel model is expressed as
\begin{equation}
    \begin{split}
        &
        \Hatt{H}{b} \SquareBrackets{n; \Theta_\ell^{\NormalBrackets{ \rm b}}} = \\
        & \sum_{\ell=1}^{L} 
        \TRx{\gamma}{\ell}{b}
        \NormalBrackets{\NoLine{a}{b}_{\rm Rx} \NormalBrackets{\varphi_\ell^{\NormalBrackets{ \rm b}}} }^{\rm H}
        \NoLine{a}{b}_{\rm Tx} \NormalBrackets{\vartheta_\ell^{\NormalBrackets{ \rm b}}}
        {\rm e}^{-j 2 \pi f_n \tau_\ell^{\NormalBrackets{ \rm b}}} 
        + \NoLine{W}{b} \SquareBrackets{n}
    \end{split}
    \label{eq:signal_model}
\end{equation}
where $\Theta^{\NormalBrackets{ \rm b}} = \CurlyBrackets{\Theta_1^{\NormalBrackets{ \rm b}}, \ldots, \Theta_L^{\NormalBrackets{ \rm b}}}$ collects the parameter vectors of all $L$ specular \acp{MPC}, $f_n$ denotes the frequency corresponding to subcarrier index $n$ and $\NoLine{W}{b}$ represents the additive Gaussian noise matrix.
Finally, the \ac{SAGE} algorithm is applied to estimate $L$ specular \acp{MPC} and their corresponding parameter vectors $\Theta^{\NormalBrackets{ \rm b}}$.
The \ac{SAGE} configuration and estimation parameters are summarized in~\cref{tab:chSoundingParameters}.
The choice of $L=20$ provides a trade-off between capturing the dominant propagation paths and avoiding the estimation of weak, potentially noise-dominated components, while keeping the computational complexity manageable.

\begin{figure}[t]
	\centering
    \includegraphics[width=\columnwidth]{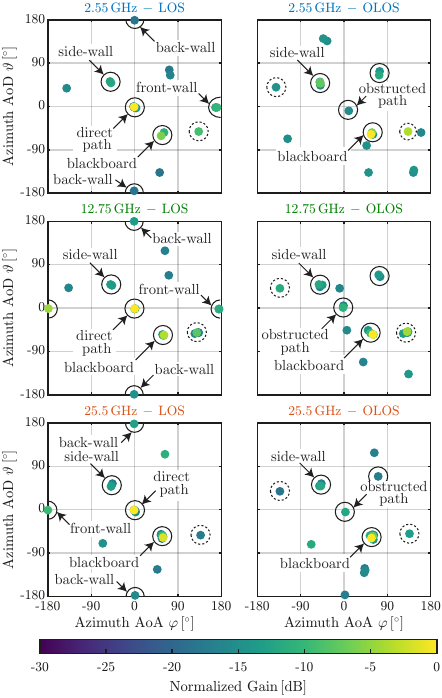}
    \caption{The extracted AoA and AoD of the extracted specular MPCs with their corresponding normalized gain. The common MPCs are highlighted by circles. LOS case: The direct path between the Tx and Rx is the strongest component across all three frequency bands. OLOS case: The reflection from the blackboard is the strongest resolved component across all three frequency bands.}
	\label{fig:SAGE_AoA_vs_AoD}
\end{figure}

\begin{figure}[t]
	\centering
    \includegraphics[width=\columnwidth]{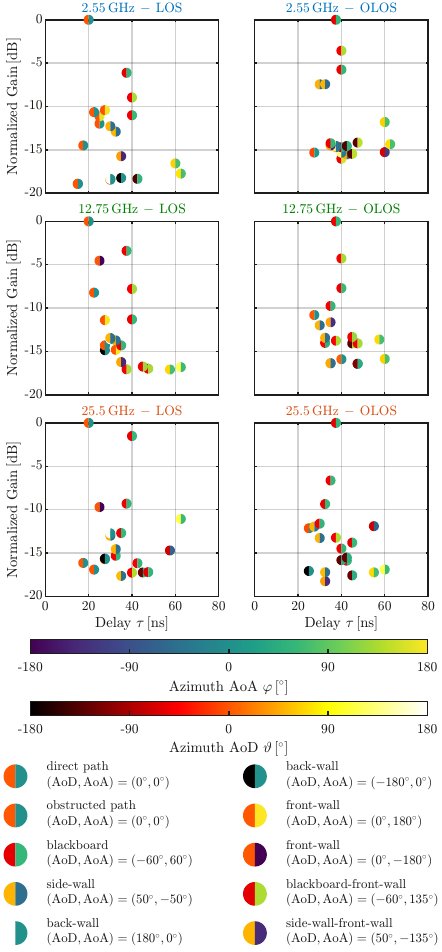}
    \caption{The extracted delays and normalized gains of the specular MPCs, with the corresponding AoD and AoA indicated by color-coded markers. Selected MPCs of particular interest are highlighted.}
	\label{fig:SAGE_Delay_vs_Power}
\end{figure}

\begin{figure}[t]
	\centering
    \includegraphics[width=\columnwidth]{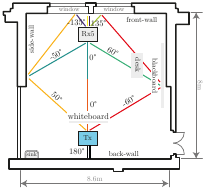}
    \caption{The considered measurement geometry showing the dominant identified MPCs, with their corresponding angular parameters indicated by color-coded markers and labels identifying the reflecting walls and objects.}
	\label{fig:scenario_with_angles}
\end{figure}

The azimuth \ac{AoA} and \ac{AoD} of the extracted specular \acp{MPC}, together with their corresponding gains, are illustrated in~\cref{fig:SAGE_AoA_vs_AoD}.
In addition, \cref{fig:SAGE_Delay_vs_Power} shows the extracted path gains as a function of propagation delay, with the corresponding \acp{AoA} and \acp{AoD} indicated by color-coded markers for the identified \ac{MPC}.
To facilitate the identification of common propagation paths across frequency bands, the corresponding \acp{MPC} are highlighted by circles in~\cref{fig:SAGE_AoA_vs_AoD}.
Solid circles indicate the direct or obstructed path and first-order reflections, whereas dashed circles identify second-order reflections. 
For clarity, the analysis is restricted to the Rx5 measurement position. 
Furthermore, to allow for better comparability between different frequency bands, we normalize the extracted path gains, such that the strongest \ac{MPC} in each band is set to 0\,dB.
Note that the normalization enables a comparison of the relative contributions of individual propagation paths within each frequency band, but does not provide a direct comparison of their absolute received powers across frequency bands.
The measurement geometry, together with the dominant identified \acp{MPC} and their corresponding angular parameters, is illustrated in~\cref{fig:scenario_with_angles}, using the same color coding as in~\cref{fig:SAGE_AoA_vs_AoD}. 
In this representation, we distinguish reflections from four major objects in the environment: the blackboard, the side-wall (opposite the blackboard), the back-wall (behind the \ac{Tx}) and the front-wall (the wall with windows behind the \ac{Rx}). 
Although multiple \acp{MPC} may exhibit similar \ac{AoA}--\ac{AoD} combinations, we consider only the strongest component associated with each angular pair to keep the discussion focused on the dominant propagation mechanisms.

\textbf{LOS Scenario:} 
The strongest component across all three frequency bands corresponds to the direct path, located at approximately $(\tau_\ell,\vartheta_\ell,\varphi_\ell)=(20\,\mathrm{ns}, 0^\circ, 0^\circ)$. 
The second strongest component originates from a reflection at the blackboard and is located at approximately $(37.5\,\mathrm{ns}, -60^\circ, 60^\circ)$. 
Its normalized gain increases from $-6$\,dB at sub-6\,GHz to $-3.5$\,dB at mid-band and $-1$\,dB at \ac{MMW}, indicating an increasingly dominant contribution relative to the direct path. 
Another common component originates from the side-wall and is located at approximately $(30\,\mathrm{ns}, 50^\circ, -50^\circ)$, exhibiting a consistent normalized gain of approximately $-13$\,dB across all three frequency bands.
A further common component is associated with a reflection from the back-wall at approximately $(30\,\mathrm{ns}, \pm 180^\circ, 0^\circ)$. Its normalized gain increases from $-18$\,dB at sub-6\,GHz to $-15$\,dB at mid-band and $-12$\,dB at \ac{MMW}. 
Similarly, a reflection from the front-wall is observed at approximately $(25\,\mathrm{ns}, 0^\circ, \pm 180^\circ)$. 
Unlike the back-wall reflection, its relative strength does not exhibit a monotonic frequency dependence, with normalized gains of approximately $-10$\,dB at sub-6\,GHz and \ac{MMW}, and $-4.5$\,dB at mid-band.
In addition to these first-order reflections, two second-order reflections are identified: blackboard-to-front-wall and side-wall-to-front-wall reflections. 
The former is located at approximately $(40\,\mathrm{ns}, -60^\circ, 135^\circ)$, with its normalized gain decreasing from approximately $-8$\,dB at sub-6\,GHz and mid-band to $-17$\,dB at \ac{MMW}. 
The latter is located at approximately $(35\,\mathrm{ns}, 50^\circ, -135^\circ)$ and exhibits normalized gains of approximately $-15$\,dB and $-16$\,dB at sub-6\,GHz and mid-band, respectively, while no corresponding component is detected at \ac{MMW}.

\textbf{OLOS Scenario:} 
When the whiteboard obstructs the direct propagation path, the component associated with the direct-path direction is still detected at approximately $(27.5\,\mathrm{ns}, 0^\circ, 0^\circ)$, but with considerably reduced relative strength. 
Its normalized gain is approximately $-15$\,dB at sub-6\,GHz and $-12$\,dB at both mid-band and \ac{MMW}. 
Consequently, the strongest resolved component across all three frequency bands corresponds to the reflection from the blackboard, located at approximately $(37.5\,\mathrm{ns}, -60^\circ, 60^\circ)$.
Interestingly, the delay of the component associated with the direct-path direction increases from approximately $20\,\mathrm{ns}$ in the \ac{LOS} scenario to $27.5\,\mathrm{ns}$ under \ac{OLOS} conditions, whereas the delay of the blackboard reflection remains unchanged at $37.5\,\mathrm{ns}$.
The side-wall reflection remains detectable at approximately $(30\,\mathrm{ns},50^\circ,-50^\circ)$, with a normalized gain of approximately $-7$\,dB at sub-6\,GHz and $-12$\,dB at both mid-band and \ac{MMW}. 
In contrast to the \ac{LOS} scenario, the back-wall reflection is detected only at \ac{MMW}, at approximately $(30\,\mathrm{ns}, \pm 180^\circ, 0^\circ)$, with a normalized gain of $-17$\,dB. 
No corresponding reflection from the front-wall is identified under \ac{OLOS} conditions.
Regarding the second-order reflections, the blackboard-to-front-wall component remains detectable at approximately $(40\,\mathrm{ns}, -60^\circ, 135^\circ)$. 
It represents the second strongest resolved component at sub-6\,GHz and mid-band, with normalized gains of approximately $-3.5$\,dB and $-4.5$\,dB, respectively. 
At \ac{MMW}, however, its relative strength is considerably lower, with a normalized gain of approximately $-13$\,dB. 
The side-wall-to-front-wall reflection is also detected at approximately $(35\,\mathrm{ns}, 50^\circ, -135^\circ)$, exhibiting normalized gains of approximately $-15$\,dB, $-11$\,dB and $-18$\,dB at sub-6\,GHz, mid-band and \ac{MMW}, respectively.

\section{Conclusion} \label{sec:conclusion}
In this paper, we present double-directional 16$\times$16 \ac{MIMO} channel measurements in an indoor lecture hall at 2.55\,GHz, 12.75\,GHz, and 25.5\,GHz, enabling a comparative characterization of propagation across the sub-6\,GHz, mid-band and \ac{MMW} frequency ranges.

The path-loss analysis reveals that the measured large-scale propagation characteristics are generally consistent with the generic \ac{3GPP} indoor-office reference models, while revealing an increasing \ac{PLE} with frequency.
Furthermore, the results highlight the impact of obstruction and the importance of distinguishing between \ac{LOS}, \ac{OLOS} and \ac{NLOS} conditions in indoor channel modeling.
Moreover, compared with \ac{LOS}, \ac{OLOS} consistently exhibits larger delay spreads and lower $K$-factors, whereas differences across frequency bands remain relatively small.
Overall, the measured delay spreads and $K$-factors are similar to the corresponding \ac{3GPP} reference values.
Across the considered frequency bands, delay spreads generally decrease, while $K$-factors increase with frequency.
In the angular domain, the measured angular spreads remain largely comparable across all three frequency bands, with \ac{OLOS} conditions exhibiting increases of approximately 5$^\circ$ to 10$^\circ$ relative to \ac{LOS}.
Furthermore, the measured angular spreads are generally in good agreement with the \ac{3GPP} reference models.

Finally, the specular \ac{MPC} analysis reveals frequency-dependent variations in the relative contributions of dominant propagation mechanisms. 
Under \ac{LOS} conditions, the direct path remains dominant across all bands, whereas under \ac{OLOS} conditions, the blackboard reflection becomes the strongest resolved component. 
Notably, some strong reflections exhibit increased normalized gains at higher frequencies, despite the generally higher propagation losses expected in these bands. 
While first-order reflections show consistent delays and angular characteristics across frequency bands, second-order reflections exhibit greater variations in gain and detectability.
These findings highlight the importance of considering both the propagation environment and the frequency-dependent contributions of individual \acp{MPC} when characterizing indoor channels across different frequency bands.

\bibliography{references}
\bibliographystyle{IEEEtran}

\end{document}